\def\version{23 December 2026}

\documentclass[reqno]{amsart}
\usepackage{amssymb,epsfig,graphics,graphicx,hyperref,bbm,color,dsfont}
\usepackage{pgf,pgfarrows,pgfnodes,pgfautomata,pgfheaps,pgfshade}

\usepackage{outlines}

\usepackage{amsmath}
\DeclareRobustCommand{\[}{\begin{equation}}
	\DeclareRobustCommand{\]}{\end{equation}}
\usepackage{multicol}
\usepackage{enumitem}
\usepackage{tikz}
\usepackage{wasysym}
\usetikzlibrary{arrows.meta}
\usetikzlibrary{matrix,arrows,decorations.pathmorphing,positioning}
\usepackage{nicefrac}
\usepackage[style=numeric,giveninits=true,maxbibnames=9,isbn=false,doi=false,url=false]{biblatex}
\renewbibmacro{in:}{}
\definecolor{gray}{rgb}{0.93,0.93,0.93}
\definecolor{light-gold}{rgb}{0.99,0.97,0.78}

\calclayout

\definecolor{gold}{rgb}{0.7,0.55,0}

\hypersetup{colorlinks=true,linkcolor=blue,citecolor=blue}
\def\be{\begin{equation}}
	\def\ee{\end{equation}}
\def\bm{\begin{multline}}
	\def\bfig{\begin{figure}[htb]}
		\def\efig{\end{figure}}
	\newcommand{\dd}{{\rm d}}
	\newcommand{\e}[1]{\,{\rm e}^{#1}\,}
	\newcommand{\ii}{{\rm i}}
	
	\def\Tr{{\operatorname{Tr\,}}}
	\def\Z{\mathbb{Z}}
	\def\R{\mathbb{R}}

	\def\n{\mathbf{n}}
	\def\m{\mathbf{m}}

	\newcommand{\scr}[1]{^{\scriptscriptstyle (#1)}}
	\def\scri{\scr{1}}
	\def\T{\mathbb{T}}
	\def\vp{\varphi}
	\renewcommand{\L}{\Lambda}
	\newcommand{\Om}{{\Omega}}
	\newcommand{\om}{{\omega}}
	\renewcommand{\i}{{\mathbf{1}}}
	\renewcommand{\P}{\mathbb{P}}

	\numberwithin{equation}{section}
	\newtheorem{theorem}{Theorem}[section]
	\newtheorem{proposition}[theorem]{Proposition}
	\newtheorem{lemma}[theorem]{Lemma}
	\newtheorem{corollary}[theorem]{Corollary}
	\theoremstyle{definition}
	\newtheorem{remark}[theorem]{Remark}

	\newtheorem*{definition}{Definition}

	\newcommand{\eps}{{\varepsilon}}
	\newcommand{\bbC}{{\mathbb C}}
	
	\newcommand{\bbN}{{\mathbb N}}

	\newcommand{\bbT}{{\mathbb T}}
	\newcommand{\bbZ}{{\mathbb Z}}

	\newcommand{\caH}{{\mathcal H}}
	\newcommand{\caI}{{\mathcal I}}

	\newcommand{\bss}{{\boldsymbol s}}

	\newcommand{\bs}{\boldsymbol}
	
	\def\qdimervbw{\lower 2mm \hbox{\includegraphics[height=6mm]{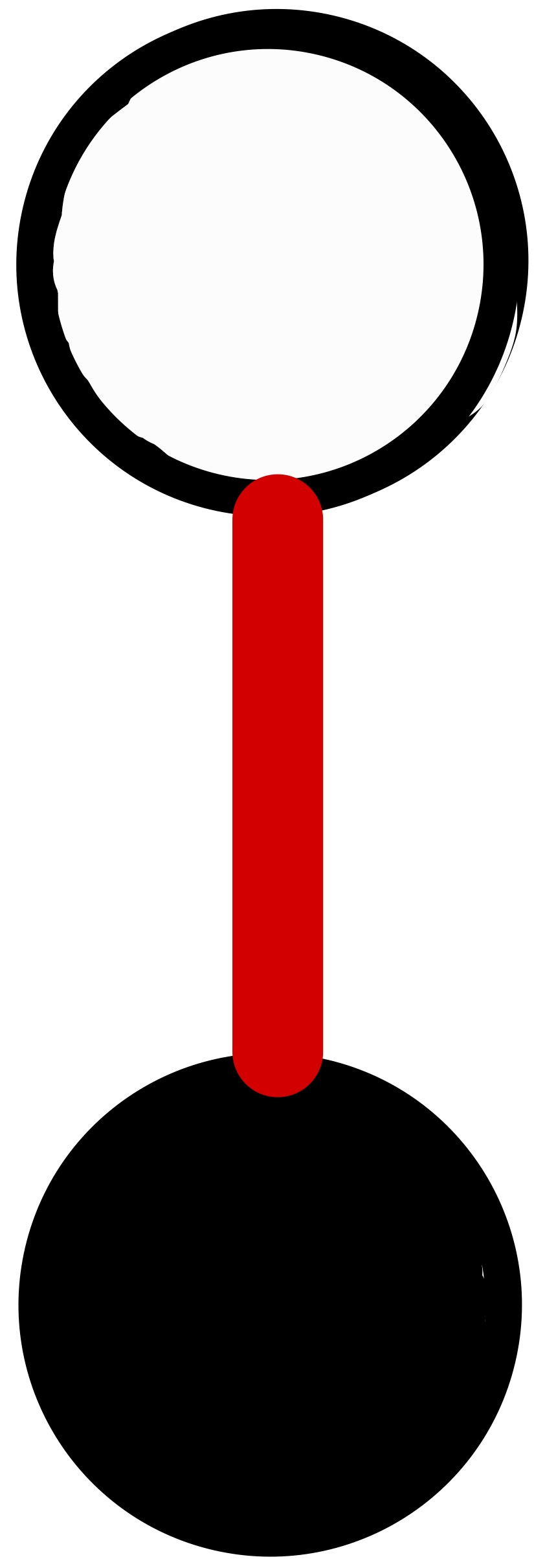}}}
	\def\qdimervwb{\lower 2mm \hbox{\includegraphics[height=6mm]{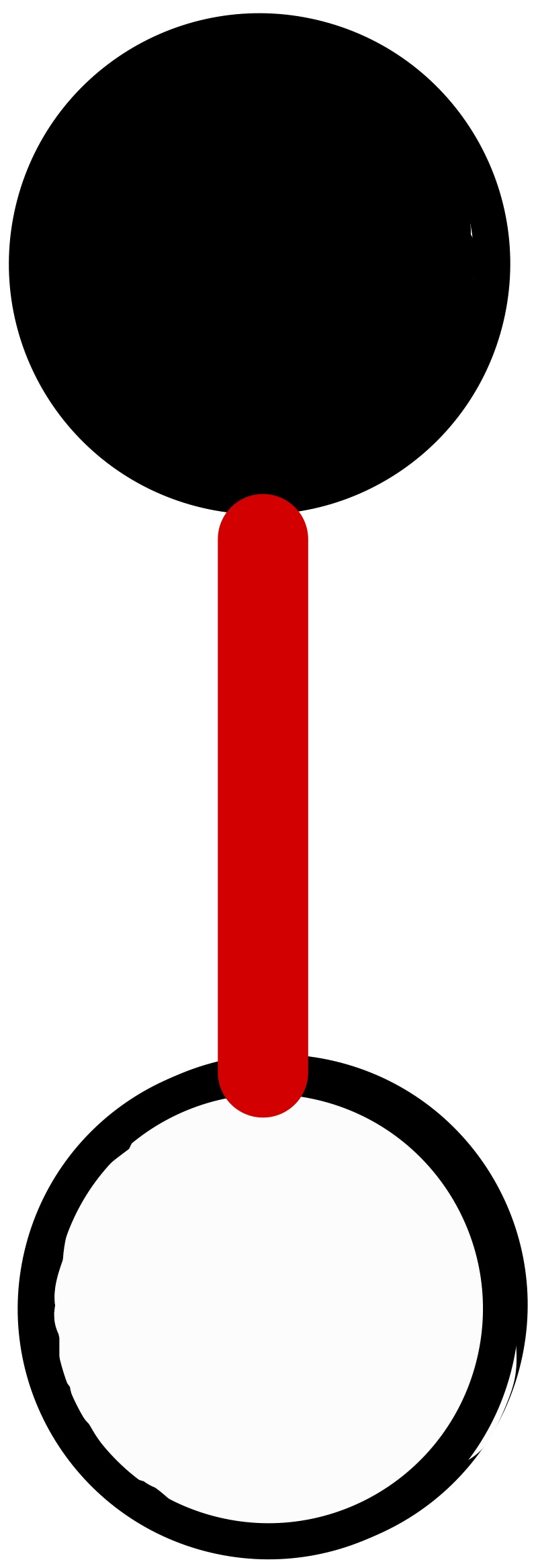}}}
	\def\qdimernewb{\lower 2mm \hbox{\includegraphics[width=6mm]{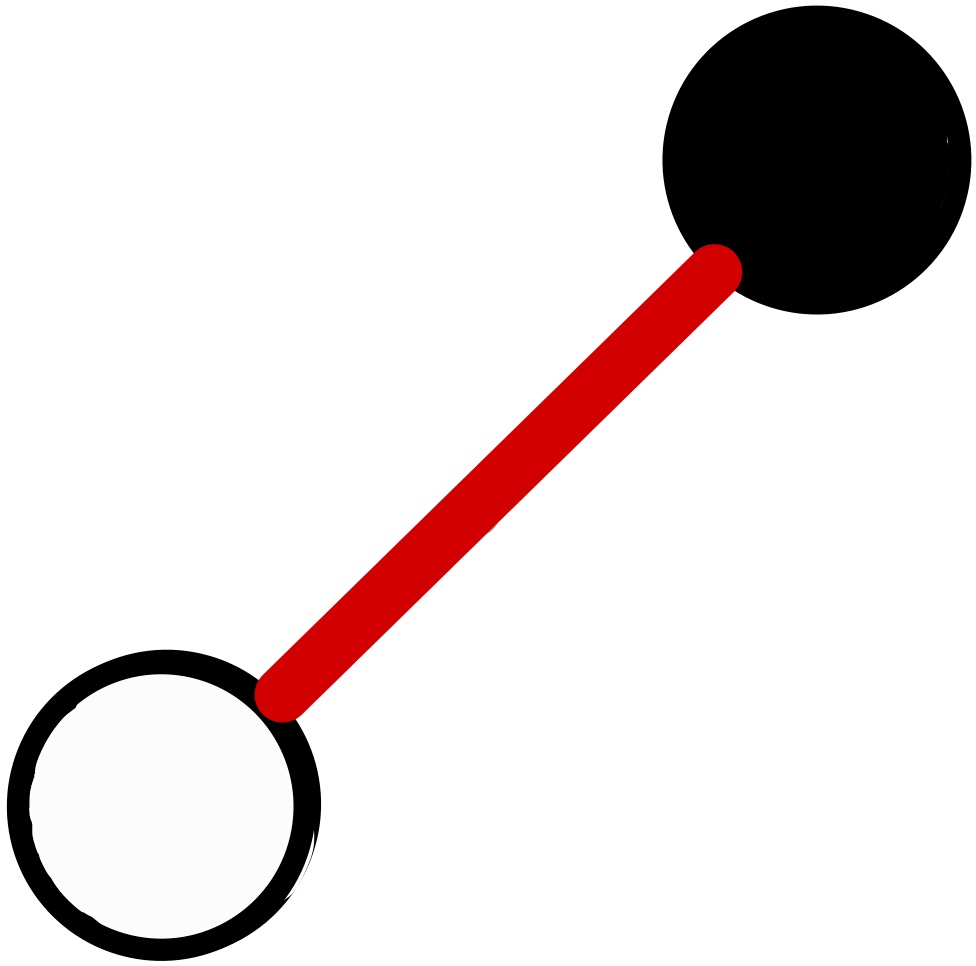}}}
	\def\qdimernebw{\lower 2mm \hbox{\includegraphics[width=6mm]{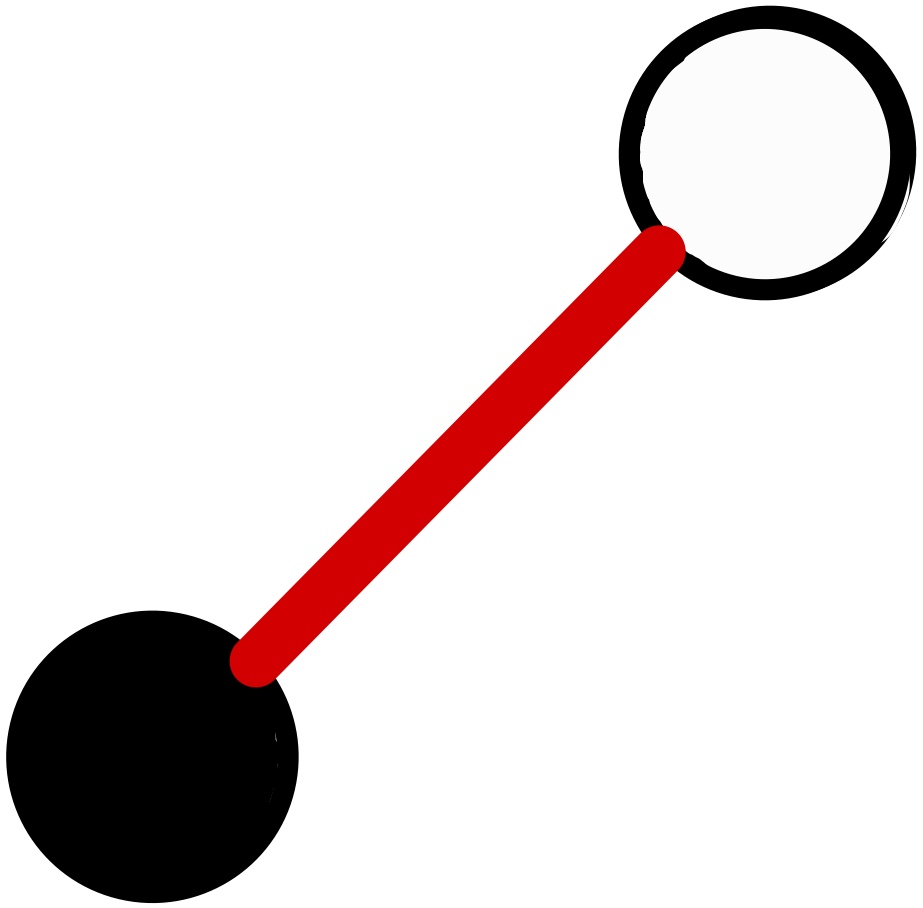}}}
	\def\qdimersewb{\lower 2mm \hbox{\includegraphics[width=6mm]{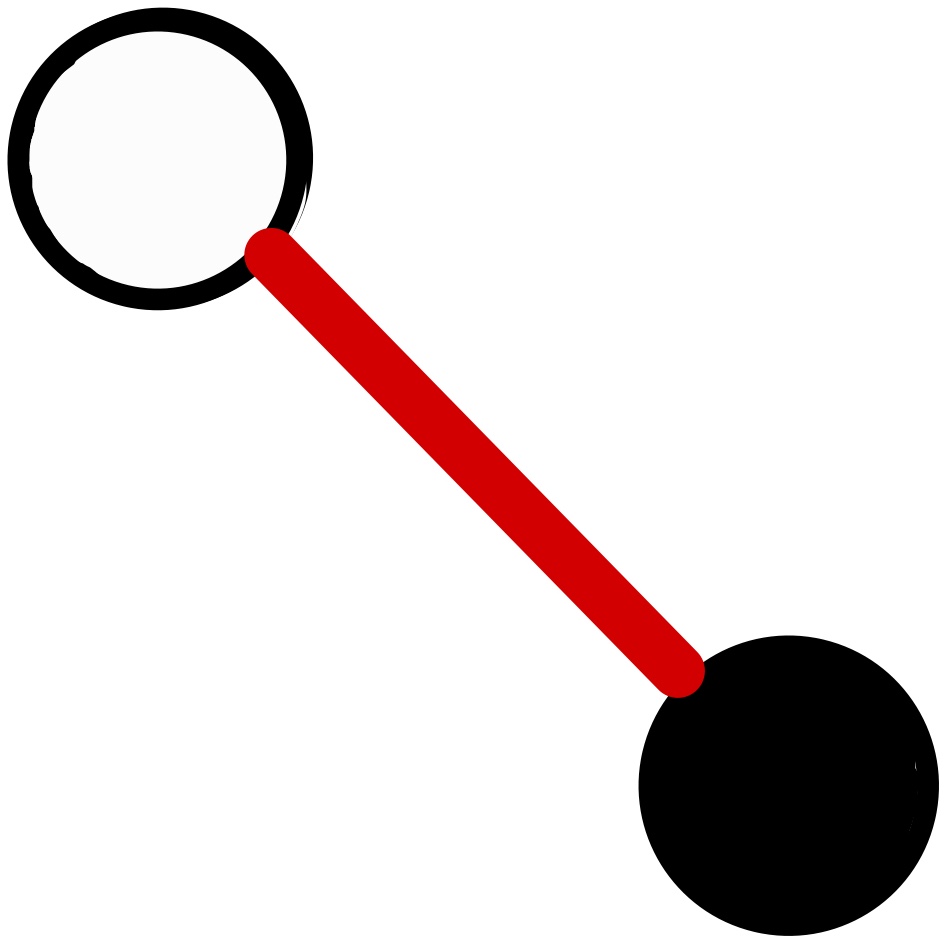}}}
	\def\qdimersebw{\lower 2mm \hbox{\includegraphics[width=6mm]{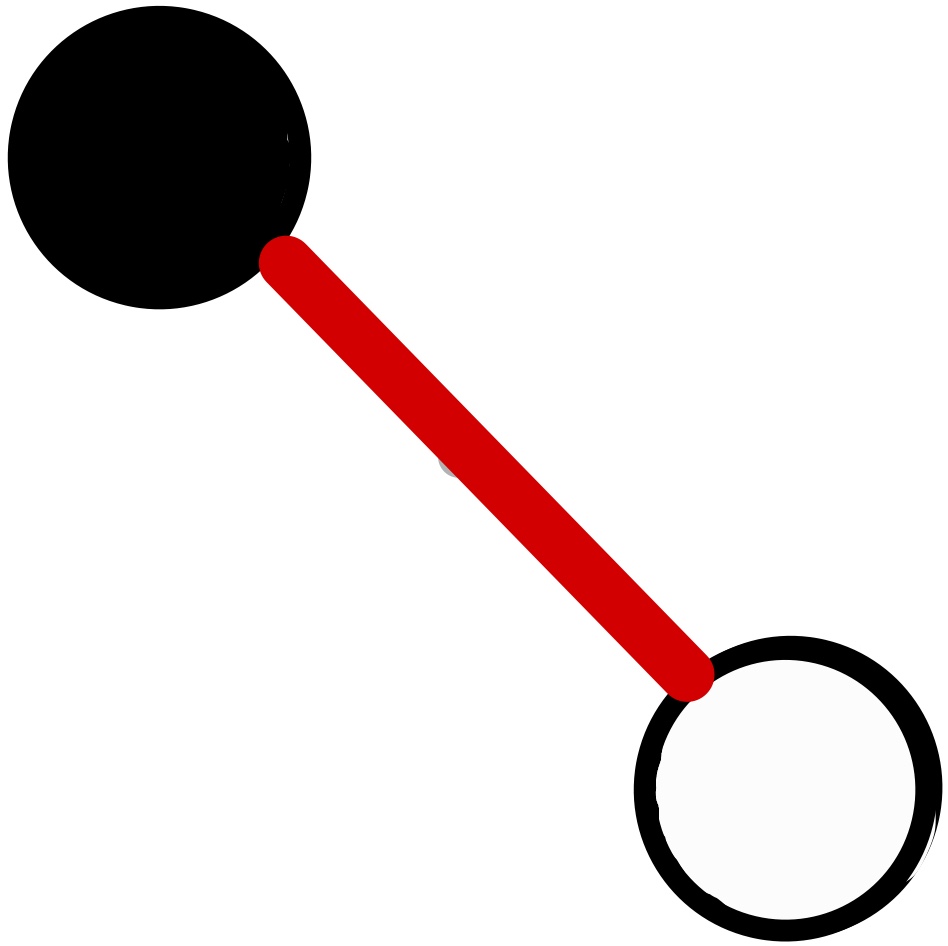}}}

	\makeatletter
	\def\tagform@#1{\maketag@@@{\scriptsize{(#1)}\@@italiccorr}}
	\makeatother
	
	\renewcommand{\eqref}[1]{(\ref{#1})}

\begin{document}
		
		{\hfill\small \version} \vspace{2mm}

		\title[Geometric correlation inequalities for the quantum XY and dimer model]{Geometric correlation inequalities \\ for the quantum XY and dimer models}
		
		\author{Lorca Heeney, Marcin Lis, Kieran Ryan, Daniel Ueltschi}
		\address{School of Mathematics, Technische Universit\"at Wien, Wiedner Hauptstr. 8-10, 1040 Wien, Austria}
		\email{lorca.heeney-brockett@tuwien.ac.at; marcin.lis@tuwien.ac.at; kieran.ryan@tuwien.ac.at}
		\address{Department of Mathematics, University of Warwick, Coventry, CV4 7AL, United Kingdom}
		\email{daniel@ueltschi.org}
		
		

		\begin{abstract}
			We prove Simon--Lieb and Messager--Miracle-Solé inequalities for the monomer-monomer correlations of the dimer model, and for the spin-spin correlations of the spin-$\frac12$ quantum XY model. We propose a new representation of the quantum XY model which we call `alternating random currents', and show that this representation is a limit of a dimer model. In particular, the representation for the quantum XY model in dimension $d$ is a limit of dimer models in dimension $d+1$.  
			In the dimer case the inequalities are proved directly, and the representations allow us to pass to the quantum case. The Simon--Lieb inequality is then used to prove various new results for the quantum XY model in dimension $d \geq 2$, which include statements concerning the translation-invariant KMS states and also the XXZ model. 
		\end{abstract}
		
		\thanks{\copyright{} 2026 by the authors. This paper may be reproduced, in its entirety, for non-commercial purposes.}
		
		\maketitle
		
		\tableofcontents

\section{Introduction}
\begin{figure}
	\includegraphics[width=12cm]{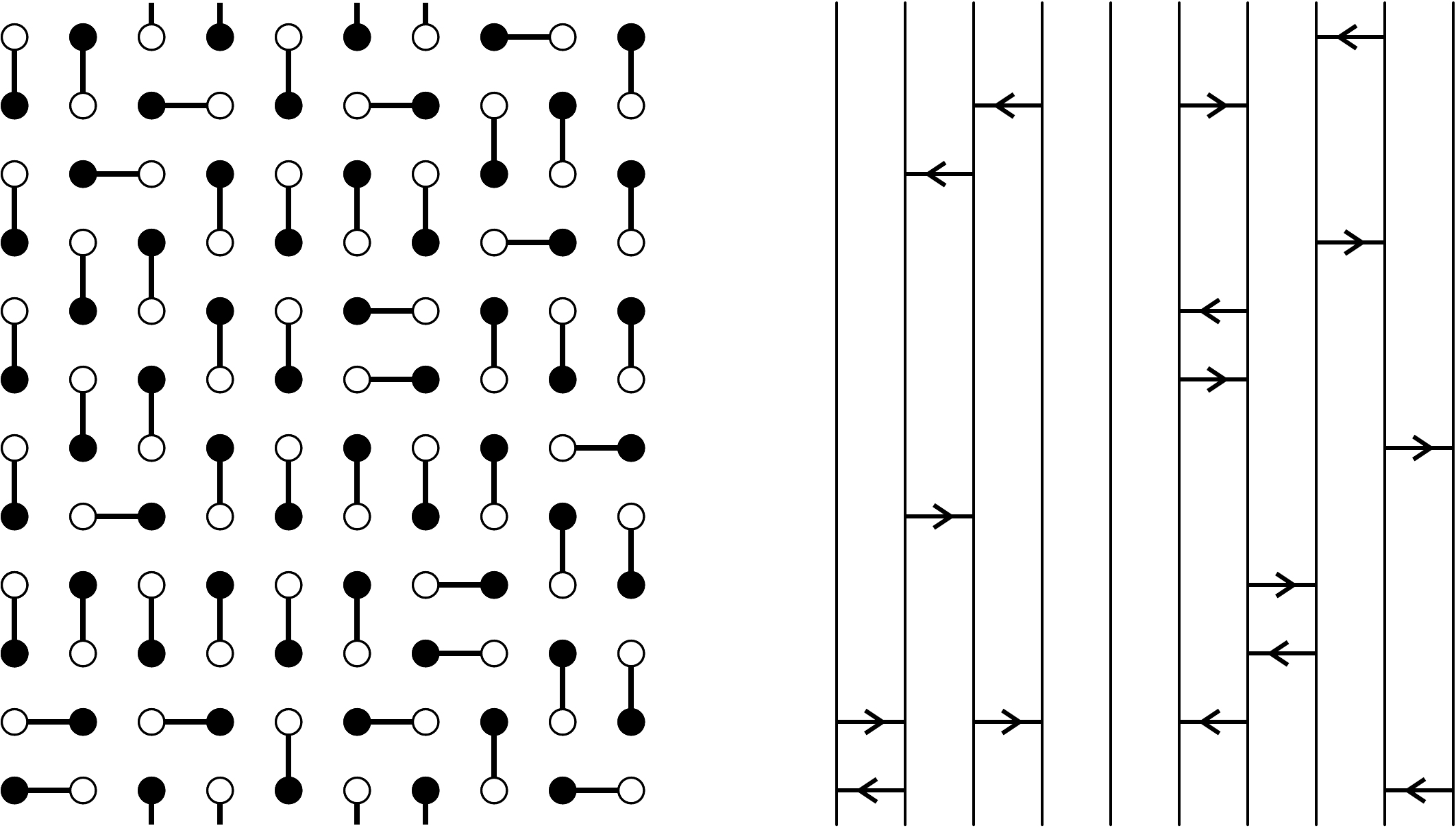}
	\caption{Illustration of a dimer model (left) and the alternating random current model (right). The graph $\Lambda$ here is one-dimensional and the alternating random current model is defined on $\Lambda\times[0,1)$. See Section \ref{sec:quantum-reps-proofs} for details.
	}
	\label{fig:dimers-currents-intro}
\end{figure}

\noindent Quantum spin systems were introduced by physicists in order to understand the magnetic properties in condensed matter. They have also proved relevant in quantum information. Their study is difficult for many reasons, such as the non-commutativity of its operators and, unlike their classical counterparts, a general lack of correlation inequalities. 
The \emph{spin $\tfrac12$ quantum XY model} is the canonical example of a quantum spin system. Some correlation inequalities of the GKS type have been proposed for it \cite{gallavotti1971proof,pearce1979simple,benassi2017correlation}, which, while useful, are not strong enough to show that spin-spin correlations are increasing in the coupling constants.\footnote{Indeed the most general such statement for the quantum Heisenberg model is proved to be false \cite{hurst-sherman}.}
\\[0.8em]
\noindent The quantum XY model is however fertile with probabilistic representations. In $d$ dimensions, it can be represented as an Ising model in $d+1$ dimensions with pair and plaquette ferromagnetic interactions \cite{gallavotti1971proof}. It is equivalent to a hard-core Bose gas which can be represented using the Feynman-Kac formula as interacting random walks \cite{conlon1991upper}. There is also a representation as a model of loops where the spin correlations are directly given by loop correlations \cite{toth1993improved,aizenman1994geometric,ueltschi2013random}. In one dimension, the model can be represented as two independent 2D Ising models \cite{ryan2026spin}, an extension of \cite{XY-ising-jullien-fields}. 
\\[0.8em]
\noindent In this work we introduce the \emph{alternating random current} model, a new representation for the quantum XY model which generalises similar representations for the classical Ising and XY models. Crucially, we show that this arises as a scaling limit of the (non-planar) \emph{dimer model}. The representation is illustrated in Fig.\ \ref{fig:dimers-currents-intro}. 
The dimer model is a central model of statistical mechanics. It is widely studied in the planar setting due to its integrability via Kasteleyn theory; for an introduction see for example \cite{dimers-gorin, dimers-kenyon, toninelli-dimers}. In higher dimensions there are fewer works \cite{chandgotia-sheffield-wolfram}. In dimension one, the quantum XY model is known to be related to a dimer model on the level of transfer matrices \cite{lieb-dimer-transfer-matrix, lieb-schultz-mattis, Stephan2021} by expressing both as free fermions; we believe our representation is the first to connect the two models probabilistically and on general graphs.
\\[0.8em]
\noindent We use this representation to prove two key inequalities: the Simon--Lieb inequality and the Messager--Miracle-Solé (MMS) inequality. 
Both are correlation inequalities that are geometric, in the sense that they explicitly involve the underlying graph. If $G_\Lambda:\Lambda\times\Lambda\to\mathbb{R}$ is a two-point function on a graph $\Lambda$, the Simon--Lieb inequality states that for vertices $o,x$ and a subset $S$ of $\Lambda$ containing $o$ and not $x$, we have
\be\label{eq:SL-general}
G_\Lambda(0,x) \le \sum_{\substack{y\in S, y'\notin S\\ y \sim y'}} w_{yy'} G_S(0,y) G_\Lambda(y',x),
\ee
where $w \geq 0$ describes the local weights of the model. The MMS inequality roughly states that $G_{\Lambda}$ is a decreasing function of the distance between the two sites. In this work, $G_{\Lambda}$ will be either the spin-spin correlation of the XY model, or the monomer-monomer correlation of the dimer model.  
\\[0.8em]
\noindent Our main results are the following:
\begin{itemize}\itemsep=0.4em
	\item The Simon--Lieb and MMS inequalities for the dimer model (Theorems \ref{thm:dimers-simon-lieb} and \ref{thm:dimers-MMS}).
	\item The Simon--Lieb and MMS inequalities for the quantum XY model (Theorems \ref{thm XY SL} and \ref{thm XY MMS}).
\end{itemize}
We would like to highlight this is the first time the Simon--Lieb inequality has been proved for a genuinely quantum spin system. The correlation inequalities are proved for the dimer model using elementary `switching-style' arguments, and are then transferred to the quantum XY model using the alternating random current model and its limiting dimer description.
\\[0.8em]
\noindent We utilise these results to prove various consequences for the quantum XY model on $\Z^d$:
\begin{itemize}\itemsep=0.4em 
	\item  A dichotomy for spin-spin correlation functions which either decay either exponentially fast (uniformly in the domain) or at most polynomially fast (Corollary \ref{cor dich XY}).
    \item The set of inverse temperatures $\beta$ for which exponential decay holds is open and the infinite volume limit state exists in this regime (Theorem \ref{thm:exp-regime}).

\item Weak absence of symmetry breaking in this regime. In particular translation-invariant KMS states agree on certain natural observables (Theorem \ref{thm KMS}).
     \item  If there is exponential decay in the XY model, then there is exponential decay in the XXZ model with $\Delta$ small enough (Theorem \ref{thm:xxz}).
\end{itemize}
Some of the consequences above, while now standard for classical spin models, acquire various new difficulties in the quantum setting, chiefly from the lack of known monotonicity in the model.
\\[0.8em]
\noindent\textbf{Background and discussion. }The Simon--Lieb inequality \eqref{eq:SL-general} is an exact \textit{equality} for Gaussian systems (i.e. for the Green's function of the random walk) and for general spin systems it is expected to be sharp in the mean-field regime $d \gg 1$ where the dominant effects are well-approximated by non-interacting random walk phemonena (e.g. as in the lace expansion) \cite{duminil2025alternative,duminil2025alternative2,panis2026reversing}.
\\[0.8em] 
\noindent The original case of the inequality was for the spin-spin correlation function of the Ising model. Simon proved \eqref{eq:SL-general} with the subscript $S$ on the right hand side replaced by $\Lambda$ (which is weaker, as in this case $G_{\Lambda}$ is monotone in the domain), and he proposed the first applications \cite{simon1980correlation}. Lieb then importantly proved the stronger version \eqref{eq:SL-general}. Shortly afterwards\footnote{
The interested reader can find an account of the storied history of the earlier discoveries in \cite[Section 2.10]{simon2026phase}.
} it was extended to the XY model \cite{Lieb,Riv}, to $n$-component models with $n \geq 4$ \cite{aizenman1980local} and later to various other systems \cite{Lis22a,garban2026small}. For one-component real-valued systems it is known for the classes of Griffiths-Simon \cite{simon1973varphi4} and of Ellis, Monroe and Newman \cite{ellis1976ghs,BFS}.
The analogous inequality for percolation models, where it is sometimes referred to as the BK inequality, has also had several fruitful applications \cite{DCT,vEGPS}.  
As far as we are aware, the only quantum model for which Simon--Lieb inequality was previously known is the quantum Ising model \cite{bjornberg2009phase}, though this is not so surprising since it can be reexpressed as a certain classical Ising model with nearest-neighbour interactions \cite{suzuki-ising}. 
\\[0.8em]
\noindent As noticed in \cite{simon1980correlation}, the inequality implies a dichotomy for the decay of the two-point function: it either decays exponentially fast, or decays no faster than polynomially with exponent $d-1$ on $\mathbb{Z}^d$. Lieb's improvement implies that the range of $\beta$ for which the decay is exponential, is an open subset. Therefore, the inequality is a bellwether for \emph{continuous phase transitions}, since it entails the continuity of the mass gap \cite{Lieb}. It is important to note that this places a limit to the validity of the inequality: It cannot hold for systems which undergo discontinuous phase transitions (as is expected in some $\varphi^6$ models).\\

\noindent The MMS inequalities are other useful geometric inequalities, which are often used to convert bounds on averaged two-point functions into stronger pointwise bounds. They have been proved for the Ising and classical XY model \cite{MMS}. Lees and Taggi proposed a set of related but weaker inequalities, but which apply to a more general class of reflection positive models, both classical or quantum \cite{lees2020site,lees2021site}.
We note that some of the MMS inequalities have also recently been found for the quantum XY model using a different method \cite{SSU}; while the results there overlap those in this paper, neither contain the other one. 
\\[0.8em]
\noindent The Simon--Lieb and Messager--Miracle-Sol\'e inequalities are invaluable tools in the proof of many old and recent results for the classical Ising and XY models \cite{DCT,DCP-2-point,vEGPS,vEL}. Random current representations have also had numerous successes since their introduction, both for classical \cite{GHS, aizenman, ADCS,ADC, duminil2018random, vEL, GPPS} and quantum systems \cite{bjornberg2009phase,bjornberg, crawford2010random}. We hope that the inequalities and techniques introduced in this work may allow for some of these to be extended to the quantum XY model.

\begin{remark} As will be explained in \cite{lorcathesis}, the random current representations of classical spin systems, such as Ising and the XY model, also arise as a similar limit of the dimer model. Thus, the dimer approach can be seen as a unified explanation for the various `switching' properties of these representations, and leads to a unified proof of the Simon--Lieb inequality in many cases where it is known.
\end{remark}

\noindent\textbf{Paper layout. }
Section \ref{sec setting} presents the main results, first for dimers then for quantum spins.
Section \ref{sec dimers} is devoted to the proof of the claims for the dimer model.
As mentioned, the main arguments are combinatorial and rely on the `switching' procedure between two independent dimer systems. 
We discuss the quantum XY model in Section \ref{sec quantum XY}. We first define the `alternating random current' representation in Subsection \ref{sec XY rep}, which we show arises as the limit of a certain dimer model in Subsection \ref{sec XY dimers}. This allows to transfer the dimer inequalities to the quantum XY model in Subsection \ref{sec proofs ineq XY}. The consequences for the quantum XY model are proven in Section \ref{sec KMS}.

		\section{Setting and results}
		\label{sec setting}
		
		\subsection{The dimer model}
		\label{sec dimer}
		
		Let $\Lambda$ be a finite connected graph with edge set $E$. We write $x \sim y$ if $xy \in E$. 
		For any subset $A \subset \Lambda$ we let $\Om^A_\Lambda$ be the set of $\om \subset E$ such that the induced degree of $\om$ is $1$ for vertices of $A^c$ and zero on $A$. The elements of $\Om^{\varnothing}_\L$ are the \emph{dimer} configurations on $\L$, and configurations in $\Om^A_\L$ are referred to as dimer configurations with \emph{monomers} at vertices of $A$.  
		\\[0.8em]
		\noindent Given a collection of weights $(w_e)_{e \in E}$ with $w_e \geq 0$, the dimer model partition function is the weighted sum $Z^\varnothing_\Lambda$, where we define 
		\be
		Z_\Lambda^{A}
		=
		\sum_{\om\in\Om^{A}_\Lambda} w(\om) \quad \text{ where } w(\om) = \prod_{e \in \om}s_e
		\ee
		for any $A \subset \Lambda$. We define the monomer-monomer correlation function for any two distinct $x,y \in \Lambda$ as
		\be
		\tilde{Z}_\Lambda^{\rm d}(x,y) = \frac{Z_{\Lambda}^{ \{ x,y \} }}{Z_\Lambda^{\varnothing}}.
		\ee

		\begin{theorem}[Simon--Lieb inequality for the dimer model]\label{thm:dimers-simon-lieb}
			Let $\Lambda$ be a finite graph and $S \subset \Lambda$. Let $o \in S$ and $x \in \Lambda \setminus S$.  
\begin{itemize}
	\item[(a)] For any $\Lambda'$ with $S \subseteq \Lambda' \subseteq \Lambda$ with $Z_{\Lambda'}^{\varnothing} \neq 0$
			\be\label{eq:dimers-simon-lieb-1}
			\tilde{Z}_\Lambda^{\rm d}(o,x)
			\le
			\sum_{\substack{y \in S, y' \in \Lambda \setminus S \\ y \sim y'}}
			w_{yy'}
			\tilde{Z}_{\Lambda'}^{\rm d}(o,y)
			\tilde{Z}_\Lambda^{\rm d}(y',x) + 
			w_{yy'}\tilde{Z}_{\Lambda'}^{\rm d}(o,y')
			\tilde{Z}_\Lambda^{\rm d}(y,x)
			.
			\ee
\item[(b)] In particular, taking $\Lambda' = S$, 
			\be\label{eq:dimers-simon-lieb-2}
			\tilde{Z}_\Lambda^{\rm d}(o,x)
			\le
			\sum_{\substack{y \in S, y' \not\in S \\ y \sim y'}}
			w_{yy'}
			\tilde{Z}_S^{\rm d}(o,y)
			\tilde{Z}_\Lambda^{\rm d}(y',x).
			\ee
\end{itemize}
		\end{theorem}
		
		Note that {in all previous cases we are aware of where both versions of the inequality are known}, the inequality in \eqref{eq:dimers-simon-lieb-2} (i.e. the improvement of Lieb) is stronger than \eqref{eq:dimers-simon-lieb-1} due to monotonicity of the two-point function in the domain. We stress that do \emph{not} have this monotonicity in the dimer model, and so neither inequality is stronger than the other.

		\begin{remark}
			Let us make some basic comments on this result. Firstly, if $\Lambda$ is bipartite (and we choose a decomposition $\Lambda = B \sqcup W$) then $ \tilde{Z}_\Lambda(o,x)$ vanishes unless $o$ and $x$ belong to different colour classes. Assuming this is the case, in the right-hand side of \eqref{eq:dimers-simon-lieb-1} one of the terms will be zero.
			Secondly, the proof extends simply to show that if both $o$ and $x$ belong to $S$, then 
			\[
			\tilde{Z}_\Lambda^{\rm d}(o,x)
			\le
			\tilde{Z}_S^{\rm d}(o,x) + 
			\sum_{\substack{y \in S, y' \not\in S \\ y \sim y'}}
			w_{yy'}
			\tilde{Z}_S^{\rm d}(o,y)
			\tilde{Z}_\Lambda^{\rm d}(y',x).
			\]
			Finally, the inequality also permits an extension to the monomer-dimer model, where the configuration space is $\cup_{A \subset \Lambda} \Om^A_\Lambda$ and $\om \in \Om^A_{\Lambda}$ is weighted according to the factor
			\[
				w_\lambda(\om) = w(\om) \times \prod_{x \in A} \lambda_x
			\] 
			for a family of non-negative vertex-weights $(\lambda_x)_{x \in \Lambda}$. If $\lambda \equiv 0$ then this reduces to the usual dimer model. If we define
			\[
				\tilde{Z}^{\rm d, \lambda}_\Lambda(x,y)  = \sum_{\substack{ \{ x,y \} \subset A \subset \Lambda \\ \om \in \Om^A_\Lambda}} w(\om) \times \prod_{x \in A \setminus \left\{ x,y \right\} } \lambda_x  / \sum_{\substack{\varnothing \subset A \subset \Lambda \\ \om \in \cup_A \Om^A_\Lambda}} w_\lambda(\om), 
			\] 
			then \eqref{eq:dimers-simon-lieb-2} becomes instead
			\[
			\tilde{Z}_\Lambda^{\rm d,\lambda}(o,x)
			\le
			\sum_{\substack{u \in S \setminus \left\{ o \right\}}} \lambda_u \tilde{Z}^{\rm d}_S(o,u) \tilde{Z}^{\rm d,\lambda}_\Lambda(u) + 
			\sum_{\substack{y \in S, y' \not\in S \\ y \sim y'}}
			w_{yy'}
			\tilde{Z}_S^{\rm d }(o,y)
			\tilde{Z}_\Lambda^{\rm d, \lambda}(y',x),
			\]
			for $o \in S$ and $x \not\in S$.
		\end{remark}

		\noindent Our next inequality is restricted to bipartite graphs.\footnote{The conclusion is easily seen to fail otherwise.}
		\begin{definition}
		We say that a map $R : \Lambda \to \Lambda$ is a \textbf{reflection through vertices} if 
		\begin{enumerate}
	\item $R$ is an involution ($R\circ R$ is the identity),
	\item  $R:\Lambda\to\Lambda$ is a graph isometry preserving the weights $s$ and
	\item the set of fixed points of $R$, denoted $\partial_R$, is such that each $x \in \Lambda \setminus \partial_R$ is disconnected from $R(x)$ by $\partial_R$. 
		\end{enumerate}
		\end{definition}
		Two vertices $x,y$ are said to lie on the same side of the plane of reflection if there is a path of vertices from $x$ to $y$ in $\Lambda$ which is disjoint from $\partial_R\Lambda$.
		
		\begin{theorem}[Messager-Miracle-Solé inequality for the dimer model]\label{thm:dimers-MMS}
			Let $\Lambda$ be a finite bipartite connected graph and $R$ a reflection through vertices. Colour its bipartite classes black and white, labelling $W$ the white vertices and $B$ the black. Let $x,y\in\Lambda$ lying on the same side of the plane of reflection, with $x\in B$, $y\in W$. Then
			\be
			\tilde{Z}_\Lambda^{\rm d}(x,y) \ge \tilde{Z}_\Lambda^{\rm d}(x,R(y)).
			\ee
		\end{theorem}

		\subsection{The quantum XY model}
		\label{sec XY}
		
		Let $(\Lambda,E)$ be a finite graph. The Hilbert space for spin-$\frac12$ systems is
		\be
		\caH_\Lambda = \otimes_{x \in \Lambda} \bbC^2 \simeq \ell^2(\Omega_\Lambda).
		\ee
		Here $\Omega_\Lambda = \{-1,+1\}^\Lambda$ is the set of Ising configurations on $\Lambda$.
		Let $\sigma_x\scr i$, $i=1,2,3$ be the Pauli operators at site $x \in \Lambda$. These are defined by their action on the elements
	$|\omega\rangle = \bigotimes_{x\in \L} e_{\om_x} \in \caH_\Lambda$, for each corresponding $\omega \in \Omega_\Lambda$, where $e_{+1}, e_{-1}$ are basis vectors of $\bbC^2$. The action is given by
		\be
			\sigma_x\scr1 |\omega\rangle = |\omega\scr x \rangle \quad 
			\sigma_x\scr2 |\omega\rangle = \ii \omega_x |\omega\scr x \rangle \quad
			\sigma_x\scr3 |\omega\rangle = \omega_x |\omega\rangle ,
		\ee
		where 
		\[
	 (\omega\scr x)_y = \begin{cases} \omega_y & \text{if } y \neq x, \\ -\omega_x & \text{if } y=x; \end{cases}.
		\] 
		These operators satisfy the commutation relations
		\be
		[\sigma_x\scr{i}, \sigma_y\scr{j}] = 2\ii \delta_{x,y} \epsilon_{ijk} \sigma_x\scr{k},
		\ee
		where $\delta_{x,y}$ is the Kronecker symbol, and $\epsilon_{ijk}$ is the Levi-Civita symbol. 
		We also introduce the operators $\sigma_x\scr\pm$, given by
		\be
		\sigma_x\scr+ = (\sigma_x\scr1 + \ii \sigma_x\scr2) / 2 \qquad \text{ and }\qquad \sigma_x\scr- = (\sigma_x\scr1 - \ii \sigma_x\scr2) / 2.
		\ee
		In the basis of Ising configurations, the action of these operators is
		\be
		\label{def sigma pm}
			\sigma_x\scr+ |\omega\rangle = \i(\omega_x = -1)|\omega\scr x \rangle \quad \text{ and }\quad
			\sigma_x\scr- |\omega\rangle = \i(\omega_x = +1) |\omega\scr x \rangle 
		\ee	
		Let $J_{xy}$ and $K_{xy}$ be the real-valued coupling constants for each edge $xy \in E$. We always assume
\[
	J_{xy} \geq 0 \quad \text{ and } K_{xy} \geq 0 \quad \text{ for all $xy \in E$.}
\] 
We also let $h_x \in \mathbb{R}$ be the local (transverse) \emph{magnetic field} at the site $x \in \Lambda$. The Hamiltonian $H_\Lambda^{XY}$ of the quantum XY model depends on all these parameters. Namely,
		\be
		\label{def XY ham}
		\begin{split}
			H_\Lambda^{XY} &= -  \sum_{xy \in E} \Bigl( J_{xy} (\sigma_x\scr+ \sigma_y\scr- + \sigma_x\scr- \sigma_y\scr+) + K_{xy} (\sigma_x\scr+ \sigma_y\scr+ + \sigma_x\scr- \sigma_y\scr-) \Bigr) -  \sum_{x \in \Lambda_L} h_x \sigma_x\scr3 \\
				       &=-\frac{1}{2}\sum_{xy \in E} \Bigl( (J_{xy} + K_{xy}) \sigma_x\scr1 \sigma_y\scr1 + (J_{xy} - K_{xy}) \sigma_x\scr2 \sigma_y\scr2 \Bigr) -  \sum_{x \in \Lambda_L} h_x \sigma_x\scr3.
		\end{split}
		\ee
		The expression of the first line is convenient for our representations; the expression of the second line is more traditional and it allows to better read the symmetries of the system. The case $J_{xy} = K_{xy}$ and $h \geq 0$ is the quantum Ising model, that can be represented as a classical Ising model and so inherits many of the standard correlation inequalities.
		
		The \emph{partition function} is $Z^{\rm XY}_\Lambda = \Tr \e{-H_\Lambda^{\rm XY}}$. (The inverse temperature  $\beta$ has been absorbed in the coupling constants). We are mainly interested in the two-point \emph{correlation functions}. We allow for the `imaginary-time" translation $t \in [0,1)$ so we consider the operators
		\be
		\sigma_x\scr\eps(t) = \e{-t H_\Lambda^{\rm XY}} \sigma_x\scr\eps \e{t H_\Lambda^{\rm XY}},
		\ee
where $\eps \in \{1,2,3,-,+\}$.
The relevant correlation functions are, with $x_1, x_2 \in \Lambda$ and $0 \leq t_1 \leq t_2 \leq 1$,
\begin{equation}\label{eq:twopoint}
			\langle \sigma_{x_1}\scr{\eps_1}(t_1) \, \sigma_{x_2}\scr{\eps_2}(t_2) \rangle_{\Lambda}^{\rm XY} 
			= \frac1{Z^{\rm XY}_\Lambda} \Tr_{\caH_\Lambda} \sigma_{x_1}\scr{\eps_1}(t_1) \sigma_{x_2}\scr{\eps_2}(t_2) \e{-H_\Lambda^{\rm XY}}
		\end{equation}
where $\eps_1,\eps_2 \in \{1,2,3,-,+\}$.

Our main result is an extension of the Simon--Lieb inequality to the quantum XY model.

		\begin{theorem}[Simon--Lieb inequality for the quantum XY model]
		\label{thm XY SL}
			Let $(\Lambda,E)$ be a general finite graph and $J_{xy},K_{xy}\geq 0$ for all $xy\in E$. We choose subsets $S\subseteq\Lambda'\subseteq\Lambda$ and take $o \in S$ and $x\in \Lambda \setminus S$. 
\begin{itemize}
\item[(a)] We have that
	\begin{equation}\label{eq:XYSimon}
	\begin{split}
	\langle \sigma_o\scr1 \sigma_x\scr1(t) \rangle_\Lambda^{\rm XY} 
	\leq \sum_{\substack{y \in S, y' \not\in S \\ y \sim y'}}   \int_0^1 
	\max(J_{yy'},K_{yy'}) \Bigl( \langle \sigma_o\scr1 \sigma_y\scr{1}(s) \rangle_{\Lambda'}^{\rm XY} \langle \sigma_{y'}\scr{1}(s) \sigma_x\scr1(t) \rangle_\Lambda^{\rm XY}\\  
	+  \langle \sigma_o\scr1 \sigma_{y'}\scr{1}(s) \rangle_{\Lambda'}^{\rm XY} \langle \sigma_{y}\scr{1}(s) \sigma_x\scr1(t) \rangle_\Lambda^{\rm XY} \Bigr) \, \dd s,
\end{split}
\end{equation} 
\item[(b)] In particular, taking $\Lambda' = S$ we have
\[
\langle \sigma_o\scr1 \sigma_x\scr1(t) \rangle_\Lambda^{\rm XY} 
\leq \sum_{\substack{y \in S, y' \not\in S \\ y\sim y'}} \int_0^1 \max(J_{yy'},K_{yy'}) \langle \sigma_o\scr1 \sigma_y\scr1(s) \rangle_S^{\rm XY} \langle \sigma_{y'}\scr1(s) \sigma_x\scr1(t) \rangle_\Lambda^{\rm XY} \, \dd s.
\]
\end{itemize}
		\end{theorem}

In this theorem one should think about the separating set actually being $S\times[0,1)$; this is why one obtains an integral over the boundary $(y,s)(y',s)$ where $y \sim y'$ and $s \in [0,1)$. 
As before, one may initially think that (b) is a better bound than (a) but this is not known since correlation functions are not known, and perhaps not even expected, to be monotone in the domain. The flexibility to interpolate between the `Simon' and `Lieb' versions by varying $\Lambda'$ will be quite helpful in applications.

\begin{remark}\label{remark:notime}
	In Lemma \ref{lemma:finenergy}, we prove the time dependence of the two-point function \eqref{eq:twopoint} is irrelevant up to multiplicative constants. Using this, we can simplify the inequality, removing the integral over $s \in [0,1)$. In particular, if $\Lambda \subset \Z^d$ and $J$ and $K$ are both constant\footnote{These restrictions are not essential, the proof of Lemma \ref{lemma:finenergy} will adapt to any setting with graphs of bounded degrees and with bounded coupling constants.} then there exists $C = C(d,J,K)$ such that
	\begin{equation}\label{eq:simonuseful}
		\langle \sigma_o\scr1 \sigma_x\scr1 \rangle_\Lambda^{\rm XY} 
		\leq C
		\sum_{\substack{y \in S, y' \not\in S \\ y \sim y'}}  \bigl( \langle \sigma_o\scr1 \sigma_y\scr1 \rangle_{\Lambda'}^{\rm XY} \; \langle \sigma_{y'}\scr1 \sigma_x\scr1 \rangle_\Lambda^{\rm XY}
		+
	\langle \sigma_o\scr1 \sigma_{y'}\scr1 \rangle_{\Lambda'}^{\rm XY} \; \langle \sigma_{y}\scr1 \sigma_x\scr1 \rangle_\Lambda^{\rm XY} \bigr).
\end{equation}
and
\begin{equation}\label{eq:liebuseful}
		\langle \sigma_o\scr1 \sigma_x\scr1 \rangle_\Lambda^{\rm XY} 
		\leq C 
		\sum_{\substack{y \in  S, y' \not\in S \\ y \sim y'}} \langle \sigma_o\scr1 \sigma_y\scr1 \rangle_ S^{\rm XY} \; \langle \sigma_{y'}\scr1 \sigma_x\scr1 \rangle_\Lambda^{\rm XY}, \\
\end{equation}
These are the forms of the inequalities that will be most useful in the sequel. If $K \equiv 0$ then we could additionally use Theorem \ref{thm XY MMS} to take $C = J$ in the above. 
\end{remark}

The inequalities permit a multitude of generalisations and variants, including:
\begin{itemize}
	\item An adaptation of Theorem \ref{thm XY SL} and Theorem \ref{thm XY MMS} to the presence of magnetic field in the $\sigma\scr1$-direction, and therefore to the infinite-volume `plus' state (constructed in \cite[Section~2]{benassi2017correlation}).
	\item A similar statement bounding the correlator $\langle \sigma\scr1_o\sigma\scr1_x(t)\rangle^{\rm XY}_{\Lambda}$ using a general connected separating set $X\subset \Lambda\times[0,1)$.
\end{itemize}
\noindent We now turn to the MMS inequalities for the quantum XY model.
The proof of the following theorem can be found in Section \ref{sec proofs ineq XY}. It uses the dimer representation and the corresponding inequality there.

		\begin{theorem}[Messager--Miracle-Solé inequalities for the quantum XY model]
		\label{thm XY MMS}
		Let $\Lambda$ be a finite graph and assume that $J_{x,y} \geq 0$ and $K_{x,y} = 0$ for all $x,y \in \Lambda$.
			\begin{itemize}
			\item[(a)] 
				Suppose that $\Lambda$ is symmetric under a reflection $R$ through vertices. Let $x,y\in\Lambda$ lying on the same side of the plane of reflection. Then for all $t \in [0,1)$, we have
			\[
			\langle \sigma_x\scr1 \sigma_y\scr1(t) \rangle_\Lambda^{\rm XY} \geq \langle \sigma_x\scr1 \sigma_{R(y)}\scr1(t) \rangle_\Lambda^{\rm XY}.
			\]
			\item[(b)] If $h \equiv 0$ then for all $x,y \in \Lambda$, $\langle \sigma_x\scr1 \sigma_y\scr1(t) \rangle_\Lambda^{\rm XY}$ is non-increasing in $t \in [0,\frac12]$ and non-decreasing in $t \in [\frac12,1]$.
			\end{itemize}
		\end{theorem}
\noindent Let $\T_L = \left\{ 0,\ldots,L-1 \right\}^d$ be the $d$-dimensional torus of side length $L \in 2\bbN$.
From Theorem \ref{thm XY MMS}, we get that for $1 \leq i,j \leq d$,
\begin{align}
\label{XY MMS simple 1}
&\langle \sigma_0\scr1 \sigma_x\scr1(t) \rangle_{\T_L}^{\rm XY} \geq \langle \sigma_0\scr1 \sigma_{x+2e_i}\scr1(t) \rangle_{\T_L}^{\rm XY}, \\
\label{XY MMS simple 2}
&\langle \sigma_0\scr1 \sigma_x\scr1(t) \rangle_{\T_L}^{\rm XY} \geq \langle \sigma_0\scr1 \sigma_{x+e_i+e_j}\scr1(t) \rangle_{\T_L}^{\rm XY}, \\
\label{XY MMS simple 3}
&\langle \sigma_0\scr1 \sigma_x\scr1(t) \rangle_{\T_L}^{\rm XY} \geq \langle \sigma_0\scr1 \sigma_{x+e_i-e_j}\scr1(t) \rangle_{\T_L}^{\rm XY},
\end{align}
provided that $0 \leq x_j \leq x_i < L / 2$. In an independent work \cite{SSU}, the following inequality is proved which is stronger than \eqref{XY MMS simple 1} and \eqref{XY MMS simple 2}:
\be
\langle \sigma_0\scr1 \sigma_x\scr1(t) \rangle_{\T_L}^{\rm XY} \geq \langle \sigma_0\scr1 \sigma_{x+e_i}\scr1(t) \rangle_{\T_L}^{\rm XY}.
\ee
This uses another representation where the quantum XY model is rewritten as a classical Ising model with additional plaquette interactions following \cite{gallavotti1971proof}. 
The inequality there involves reflections across edges and it also applies when $K_{x,y}$ is positive. 
The third inequality \eqref{XY MMS simple 3} cannot be proved with the method of \cite{SSU}. Let us also mention the Lees--Taggi inequalities \cite{lees2021site} that state that
\be
\langle \sigma_0\scr1 \sigma_x\scr1(t) \rangle_{\T_L}^{\rm XY} \geq \langle \sigma_0\scr1 \sigma_{x_i e_i}\scr1(t) \rangle_{\T_L}^{\rm XY}.
\ee
These inequalities are less detailed but they also apply to a larger class of reflection positive models.

\subsection{Alternating random currents.}\label{subsec:ARC}In order to prove the two results above, we use a new representation of the quantum XY model which we now introduce.
We suppose $K \equiv h \equiv 0$ here for simplicity. Let $\P^{\rm PP}$ be the Poisson process of rate one on the space of space-time directed edges
\[
\left\{ ((x,t),(y,t)) \mid x \sim y, x,y \in \Lambda \text{ and } t \in [0,1) \right\}
\] 
Note that the time-coordinate is taken to be periodic. For each configuration $\n \sim \P^{\rm PP}_J$ we can consider whether two conditions are fulfilled:
\begin{itemize}\itemsep=0.4em
\item (Sourceless) For each $x \in \Lambda$ the number of incoming edges to $x$ and outgoing edges from $x$ are equal.
\item (Alternating) For each $x \in \Lambda$ the incoming edges to $x$ and outgoing edges from $x$ alternate in time.
\end{itemize}
The second condition is a refinement of the first. The alternating random current (or ARC) model $\P_\L^{\rm ARC}$ can be defined, relative to $\P^{\rm PP}$ as 
\begin{equation}\label{eq:arcdef}
			\dd \P_\L^{\rm ARC}(\n) =  \frac{\i(\n \text{ alternating})}{Z^{\rm ARC}_\Lambda} \times 2^{\iota(\n)} \times \prod_{(x,t)(y,t) \in \n} J_{xy} \times \exp\Bigl(\sum_{x \in \Lambda} h_x \int_0^1 \n_x(t) \,\dd t \Bigr) \times \dd\P^{\rm PP}(\n),
\end{equation} 
where $\iota(\n)$ is the number of vertices $x \in \Lambda$ which have no incoming nor outgoing edges in $\n$. The last factor is explained in Section~\ref{sec XY rep} and uses an encoding of the current as a map $\n_x : [0,1) \to \left\{ \pm 1 \right\}$ for each $x \in \L$.
The normalisation factor $Z^{\rm ARC}_\Lambda$ then equals the partition function of the quantum XY model $Z^{\rm XY}_\Lambda$, as can be seen from a Duhamel expansion of the exponential. We can also express spin-spin correlation functions as
\[
	\langle \sigma\scr+_x\sigma\scr-_y(t) \rangle_{\Lambda}^{\rm XY} = \frac{Z^{\rm ARC}_\Lambda((x,0),(y,t))}{Z^{\rm ARC}_\Lambda},
\] 
where the numerator corresponds to currents which are alternating except for the insertion of a \emph{source} (resp. \emph{sink}) at the space-time point $(x,0)$ (resp. $(y,t)$), which forces the edges directly after and before this point to be both outgoing (resp. ingoing).
\begin{remark}
Note that if the factor $2^{\iota(\n)}$ is dropped and the condition $\left\{ \text{alternating} \right\}$ is replaced with $\left\{ \text{sourceless} \right\}$ then we recover (now ignoring the time coordinate) the random current representation of the classical XY model as used in \cite{vEL,lammers2023bijecting}. The fact that the time-direction does play a role in the ARC model can be seen as a manifestation of the \emph{non-commutativity} inherent to quantum systems.  
\end{remark}
\noindent As already mentioned, we show that the alternating random current model on $\L$ arises as a limit of a dimer model on $\L \times \mathbb{Z}_{2n}$ as $n \to \infty$. The dimer model has `horizontal' weights $\sim \frac{1}{n}$ and `vertical' weights $\sim 1$, so that in the limit there are $O(1)$ horizontal edges which are the arrows of the random current (depicted in Figure \ref{fig:dimers-currents-intro}). Note that this is a different `dimer limit' to the one considered in \cite{kenyon2025multinomial}, although it is partially related to the \emph{bead model} \cite{boutillier2009bead}, see Remark \ref{remark:bead}. Similar limits of dimer models to ours are studied in the upcoming work \cite{johnston}. One can also observe that the classical results for the quantum XY model of long range order in dimensions $d\ge3$ and lack thereof in dimension $d=2$ find their analogues for the dimer model in \cite{quitmann2023macroscopic,TaggiWu2026,KlippelTaggiWu2026}.
\\[0.8em]
\noindent In fact, it was the observation that the ARC model is a limit of the dimer model that first suggested to us that a switching property might hold true for the ARC model. We refrain from stating a `switching lemma' directly to highlight that these arguments can be instead run within the dimer model and all the well-known hallmarks of switching hold true there. For instance, out of $(\n,\n') \sim \P_\L^{\rm ARC} \otimes \P_\L^{\rm ARC}$ we can construct a family of non-intersecting loops $\mathcal{L}$ (which are exactly the scaling limit of the double-dimer loops) so that
\begin{equation}\label{eq:squared}
	\big( \langle \sigma\scr{1}_x\sigma\scr{1}_y \rangle_{\L}^{\rm XY}\big)^2 = (\P_\L^{\rm ARC} \otimes \P_\L^{\rm ARC})( x \overset{\mathcal{L}}{\longleftrightarrow} y),
\end{equation}
where $x \overset{\mathcal{L}}{\longleftrightarrow} y$ denotes $x$ and $y$ being connected by a loop. We will not use \eqref{eq:squared} in this work but rather expressions for single correlation functions in terms of currents with sources and sinks, though we expect it to find applications in the future.
\\[0.8em]
\noindent 
Later on we also consider an interacting variant which is related to the XXZ model. In one dimension, the alternating random current model coincides with a space-time limit of the \emph{six-vertex model} as studied in \cite{ryan2026spin}.
\subsection{Dichotomies and consequences.}\label{subsec:consequences}A well-known corollary of the inequalities above is the following dichotomy \cite{simon1980correlation}.

\begin{corollary}\label{cor dich XY}
	Fix $d \geq 1$ and $K\equiv0$. Let $\langle\cdot\rangle^{\rm XY}$ be any subsequential limit of $\langle \cdot \rangle^{\rm XY}_{\T_L}$ as $L \to \infty$. Then exactly one of the following holds:
	\begin{itemize}
		\item There exists $c>0$ such that $\langle \sigma_0\scr1 \sigma_x\scr1\rangle^{\rm XY} \le e^{-c|x|}$;
		\item There exists $c > 0$ such that
			\begin{equation}\label{eq:exactexp}
				\langle \sigma_0\scr1 \sigma_x\scr1 \rangle^{\rm XY} \geq c |x|^{-(d-1)}.
			\end{equation}
	\end{itemize}
\end{corollary}

\noindent The remaining results are not restricted to the case $K \equiv 0$. We let $\langle \cdot \rangle_{\Lambda,\beta}^{\rm XY}$ be the finite-volume state with parameters $(\beta J, \beta K)$. We define the set $\mathcal{L}_\beta$ to be the set of subsequential limits of finite volume states
\[
	\langle \cdot \rangle_{\Lambda_L,\beta}^{\rm XY} \quad \text{ or } \quad \langle \cdot \rangle_{\T_L,\beta}^{\rm XY}
\]
as $L \to \infty$.\footnote{Note that since we allow for not just tori $\T_L$ but boxes $\Lambda_L$ these states are not necesssarily translation invariant.} By standard compactness arguments, the set $\mathcal{L}_\beta$ is non-empty. 
In this framework, we choose a (rather weak) definition for the strongly \textbf{disordered regime} by defining $\textnormal{Exp}_{\Z^d}$ to be the subset of $\beta \in (0,\infty)$ for which there exists a state $\langle \cdot \rangle_{}^{} \in \mathcal{L}_\beta$ such that
\begin{equation}\label{eq:expdef}
	\sum_{y \in \Z^d} \langle \sigma\scr{1}_x \sigma\scr{1}_y \rangle_{}^{} < \infty \quad \text{ for some $x \in \Z^d$}.
\end{equation} 
\begin{theorem}\label{thm:exp-regime}
	Let $d \geq 1$. The set $\textnormal{Exp}_{\Z^d}$ is \textbf{open}. Moreover, if $\beta \in \textnormal{Exp}_{\Z^d}$ then 
\begin{itemize}\itemsep=0.4em
	\item $|\mathcal{L}_\beta| = 1$, that is there is uniqueness of infinite-volume limits;  
	\item there exists $c > 0$ such that
\begin{equation}\label{eq:expplusdef}
	\langle \sigma\scr1_0 \sigma\scr1_x \rangle_{\Lambda,\beta}^{\rm XY} \leq \exp(-cn) \quad \text{ for all $n \geq 1, \L \supset \L_n$ and $x \in \L$ with $|x| \geq n$.}
\end{equation} 
\end{itemize}
\end{theorem}
The uniform finite-volume decay \eqref{eq:expplusdef} will be very useful in what follows given that we do not know if $\langle \sigma\scr{1}_x \sigma\scr{1}_y \rangle_{\L,\beta}^{\rm XY}$ is monotonically increasing in $\L$. In order to prove Theorem \ref{thm:exp-regime}, we find it convenient (though not strictly necessary) to use the flexibility to vary $\L'$ in Theorem \ref{thm XY SL}. Indeed, we define for any box $\L_n, n \geq 1$ and $\L'$ containing $\L_{n+1}$
\[
\vp_\beta(\L_n; \L') :=  C(\beta) \sum_{\substack{y \in \partial \L_n \cup \partial \L_{n+1}}} \langle \sigma\scr1_0 \sigma\scr1_y \rangle_{\L',\beta}^{\rm XY},
\] 
a slight variant of the original definition in \cite{DCT}. Using Theorem \ref{thm:exp-regime}, we can show that if $\vp_\beta(\L_n,\L') < 1$ for some $\L_n$ and $\L'$ then we have uniform decay bounds in the sense of \eqref{eq:expplusdef}. Most importantly, it is easier to deduce that \eqref{eq:expdef} implies the existence of such a $\L_n$ and $\L'$ (as compared to directly trying show that the existence of $\L_n$ such that $\vp_\beta(\L_n;\L_n) < 1$) since we can first choose $n$ sufficiently large and \emph{then} take $\L'$ sufficiently large to approximate any infinite-volume state.
\\[0.8em]
\noindent For the uniqueness, it suffices to consider local operators of the form
	\[
		\eta = \sigma\scr{\zeta_1}_{x_1}\ldots\sigma\scr{\zeta_k}_{x_k}
	\] 
	where $x_1,\ldots,x_k$ all belong to the fixed box $\Lambda_n$ and $\zeta_1,\ldots,\zeta_k \in \left\{ \pm 1 \right\}$. 
	We aim to show that for all $n \geq 1$ and all $\Lambda \supset \Lambda' \supset \Lambda_{n+1}$, we have
	\begin{equation}\label{eq:quasimon}
	\langle \eta \rangle_{\Lambda,\beta}^{\rm XY} \leq \langle \eta \rangle_{\Lambda',\beta}^{\rm XY} + \varepsilon(n),
\end{equation}
where $\varepsilon(n) \to 0$ as $n \to \infty$, which implies the desired result. 
To do so, we use Proposition \ref{prop:mixing}, a variant of the Simon--Lieb inequality, which in this context can be considered as a `mixing estimate' (inspired by similar considerations in the Ising model, see e.g. \cite[Lemma 2.9]{vEGPS}):
	\begin{equation}\label{eq:TVdist}
		\langle \eta \rangle_{\Lambda,\beta}^{\rm XY} \leq \langle \eta \rangle_{\Lambda',\beta}^{\rm XY} + C(\beta) \sum_{i = 1}^k \sum_{\substack{y \in \partial\Lambda_n \cup \partial\Lambda_{n+1}}}  \langle \sigma\scr{1}_{x_i}\sigma\scr{1}_{y} \rangle_{\Lambda',\beta}^{\rm XY}. 
	\end{equation}
	\\[0.8em]
\noindent Using Theorem \ref{thm:exp-regime} we also derive other typical behaviour expected in the disordered regime, e.g. the vanishing of the spontaneous magnetisation and the differentiability of the pressure (Lemma \ref{lem:pressure}).

\subsection{The XXZ model. }\label{subsec:XXZ}
	We also manage to obtain results for the XXZ model, which has Hamiltonian
\[
H_{\Lambda, \beta}^{\rm XXZ, \Delta} := H_{\Lambda,\beta}^{\rm XY} -  \Delta\sum_{xy \in E} \sigma\scr3_x\sigma\scr3_y.
\] 
We write $\langle \cdot \rangle_{\Lambda,\beta}^{\rm XXZ,\Delta}$ for the finite-volume state under $H^{\rm XXZ,\Delta}_{\Lambda,\beta}$. 
This perturbation is well known to produce a rich phase diagram: 
In dimension $d=1$ the XXZ model is intricately linked to the six-vertex model \cite{Lieb-ice-XXZ, Sutherland1970, Baxter1971a, Baxter1971b, ryan2026spin}. 
In any dimension $d \geq 1$, the behaviour in the regime $|\Delta| < 1$ is expected to be broadly similar to the $XY$ model, whilst in the regime $|\Delta| > 1$ the Ising-like interaction in the $\sigma\scr3$ direction will dominate. This is the quantum analogue of the perturbed Heisenberg model recently studied in \cite{garban2026small}.

\begin{theorem}\label{thm:xxz}
	Let $d \geq 1$. For any $\beta \in \textnormal{Exp}_{\Z^d}$ there exists $\eps > 0$ such that for any $\Delta \in (-\eps,\eps)$ the XXZ model is in a strongly disordered phase, i.e. there exists $c > 0$ such that
	\[
	\langle \sigma\scr1_0\sigma\scr1_x \rangle_{\Lambda,\beta}^{\rm XXZ, \Delta} \leq \exp(-cn)
	\] 
	whenever $\Lambda \supset \Lambda_n$ and $|x| \geq n$.
\end{theorem}
\noindent We briefly outline the proof of Theorem \ref{thm:xxz}. As soon as $\Delta \neq 0$, the probabilistic representation of the XXZ model arises as a limit of an \emph{interacting} dimer model and as such we are not able to prove a Simon--Lieb inequality for the XXZ model. Nevertheless, we are able to prove the following crucial inequality:
	\begin{equation}\label{eq:XXZ-SL}
		\langle \sigma\scri_0\sigma\scri_x \rangle_{\Lambda,\beta}^{\rm XXZ, \Delta} \leq C(\beta) \exp( 8d |\Delta| \, |S|)  \sum_{\substack{y \in S, y' \not\in S \\ y \sim y'}} \big< \sigma\scri_0\sigma\scri_y \big>_{S,\beta}^{\rm XY} \big< \sigma\scri_{y'}\sigma\scri_{x} \big>_{\Lambda,\beta}^{\rm XXZ, \Delta}.
	\end{equation} 
	We draw the attention of the reader to two unusual features of \eqref{eq:XXZ-SL}, namely that it mixes correlation functions of the XXZ and XY models, and that the prefactor on the right hand side depends on $S$.\footnote{Which would of course render the usual Simon--Lieb inequality completely useless.} To apply \eqref{eq:XXZ-SL}, the idea is to use the exponential decay of the XY model (and Theorem \ref{thm:exp-regime}) to first find a set $S$ for which 
	\begin{equation}\label{eq:prexxz}
		C(\beta)  \sum_{\substack{y \in S, y' \not\in S \\ y \sim y'}} \langle \sigma\scri_0\sigma\scri_y \rangle_{S,\beta}^{\rm XY} < \frac{1}{4},
	\end{equation}
	and then to choose $|\Delta|$ sufficiently small so \eqref{eq:prexxz} is still small after multiplying by $\exp( 8d |\Delta| \, |S|)$, from which we deduce exponential decay for the XXZ model using \eqref{eq:XXZ-SL}. 
\\[0.8em]
\noindent We now explain where \eqref{eq:XXZ-SL} comes from. The XXZ model, viewed as a perturbation of the XY model, also has an alternating random current representation. The primary difference is that the weight of a current $\n^{\rm XXZ}$ is not just \eqref{eq:arcdef} but must be modified to include a interaction term
	\[
		\exp\Big(\Delta \sum_{xy \in E} \int_0^1 \n^{\rm XXZ}_x(t) \n^{\rm XXZ}_y(t) \, \dd t\Big).
	\]
	We now apply the switching arguments from Section \ref{sec dimers} to an XXZ current in $\Lambda$ with an XY (i.e. $\Delta = 0$) current in $S$. Clearly, the weight is no longer preserved by the switching arguments in Section \ref{sec dimers}, but we can at least crudely bound from above the (log)-change in weight by $(8d)|\Delta| S$ since the XXZ current is only modified within $S$.

	\subsection{The pressure and KMS states. }\label{subsec:KMS} Let $\mathfrak{A}$ be the algebra of quasi-local operators, defined as the completion with respect to the operator norm of the $C^*$-algebra of local observables. We consider translation-invariant \textbf{KMS states}, which are positive, normalised linear functionals $\tau : \mathfrak{A} \to \mathbb{C}$ which satisfy the so-called KMS condition. They should be considered as the quantum analogue of classical Gibbs states, and have various equivalent definitions \cite{israel,brat2}, especially when one restricts to translation invariant states. We will only need a characterisation in terms of the pressure, see \eqref{eq:tangent}. We prove the following, which seems to be the first non-perturbative result concerning the structure of KMS states in the entire disordered phase.

\begin{theorem}[Weak absence of symmetry breaking]\label{thm KMS}
	Fix $\beta \in \textnormal{Exp}_{\Z^d}$. Let $\tau$ and $\tau'$ be two translation-invariant KMS states for the XY interaction at inverse temperature $\beta$. 
	\begin{enumerate}
		\item We have
			\begin{equation}\label{eq:S1KMS}
				\tau(\sigma^1_{x_1}\ldots \sigma^1_{x_k}) = \tau'(\sigma^1_{x_1}\ldots \sigma^1_{x_k}) =  0
			\end{equation} 
			for any distinct $x_1,\ldots,x_k \in \Z^d$ with $k \geq 1$ \textbf{odd}.\\[0.2em]
		\item Suppose $K \equiv 0$. Then, 
			\begin{equation}\label{eq:S2KMS}
				\tau(\sigma^1_{x_1}\ldots \sigma^1_{x_k}) = \tau(\sigma^2_{x_1}\ldots \sigma^2_{x_k})
			\end{equation} 
			for any $x_1,\ldots, x_k \in \Z^d$ and any $k \geq 1$.\\[0.2em]
		\item We have
			\begin{equation}\label{eq:S3KMS}
				\tau(\sigma^3_{x_1}\ldots \sigma^3_{x_k}) = \tau'(\sigma^3_{x_1}\ldots \sigma^3_{x_k})
			\end{equation} 
			for any distinct $x_1,\ldots,x_k \in \Z^d$ and $k \geq 1$.
	\end{enumerate}
\end{theorem}
\noindent The space of observables considered in \eqref{eq:S3KMS} span exactly the algebra $\mathfrak{A}\scr3$ of operators which are diagonal in the basis $|\omega\rangle$ indexed by $\omega \in \{ \pm 1 \}^{\Z^d}$. Thus, \eqref{eq:S3KMS} could be rephrased as the uniqueness of KMS states when restricted to $\mathfrak{A}\scr3$.
\\[0.8em]
\noindent Unfortunately, Theorem \ref{thm KMS} falls short of two structural results which we expect to be true. The first is that for any $\beta \in \textnormal{Exp}_{\Z^d}$ there is a unique translation-invariant KMS state (i.e. without any restrictions on the observables in \eqref{eq:S1KMS} and \eqref{eq:S3KMS}). The second is that if $K \equiv 0$ then in the disordered regime the translation-invariant KMS state should be invariant under the $U(1)$ symmetry 
\[
	(\sigma\scr{1},\sigma\scr{2}) \mapsto (\cos \theta \sigma\scr{1} - \sin\theta \sigma\scr{2}, \sin \theta \sigma\scr{1} + \cos \theta \sigma\scr{2}),
\]
which \eqref{eq:S2KMS} can be considered as partial progress towards. In dimension two this, and therefore \eqref{eq:S2KMS}, is known \cite{frohlich1981absence}.
\\[0.8em]
To prove Theorem \ref{thm KMS} we follow a classical route. 
A translation-invariant state $\tau$ satisfies the KMS condition (for the interaction $\Phi$) if and only if is tangent to the pressure in the sense that for all translation-invariant interactions $\Psi$ we have
\be
\label{eq:tangent}
P(\Phi + \Psi) \geq P(\Phi) - \tau(A_\Psi),
\ee
where $A_\Psi$ is the quasi-local operator from the interaction $\Psi$ defined by
$A_\Psi = \sum_{X \ni 0} \frac1{|X|} \Psi_X$,
and the pressure is defined $P(\Phi)= \lim_{L\to\infty} P_L(\Phi)$, where $P_L(\Phi)=\frac1{L^d} \log \Tr \e{-H_{\T_L}^\Phi}$ \cite{israel,brat2}.
We write 
\be\label{eq:pressure-short}
P_{L,A}(\lambda) = P_L(\Phi^{\rm XY}+ \lambda \Psi^A) \quad \text{ and } \quad P_{A}(\lambda) = P(\Phi^{\rm XY}+ \lambda\Psi^A),
\ee
where $\Phi^{\rm XY}$ is the XY interaction corresponding to \eqref{def XY ham} and $\Psi^A$ is the translation-invariant interaction generated by $A \in \mathfrak{A}$, see \eqref{eq:pressuredef}.
It follows from the tangent condition that if $P_{A}(\lambda)$ is differentiable at $\lambda=0$, then any KMS state $\tau$ satisfies
\be
\tau(A) = \frac{\rm{d}}{\rm{d}\lambda} P_{A}(0).
\ee
Our argument proves this differentiability for certain operators $A$.
The crucial input is to use both that $\beta \in \textnormal{Exp}_{\Z^d}$ and a generalisation of the Simon--Lieb inequality (Proposition \ref{prop:mixing}) to prove that
\begin{equation}\label{eq:lipschitz}
	\frac{\rm{d} }{\rm{d} \lambda }P_{L,A}(\lambda)  - \frac{\rm{d}}{\rm{d} \lambda}P_{L,A}(0)  \leq \chi(A,\beta) \lambda \quad \text{ for all $L \geq 1$ and $\lambda \in [0,\eps(A,\beta)]$},
\end{equation} 
for constants $\chi(\Phi,\beta) < \infty$ and $\eps = \eps(\Phi,\beta) > 0$ which are of course independent of $L$. Alone this would not suffice and the limitation of our method is primarily that we restrict to $A \in \mathfrak{D}$ such that $P_{L,A}(\lambda)$ is \textbf{even} in $\lambda$. 
Together, these do suffice to ensure the limiting pressure $P_{A}(\lambda)$ is differentiable at $\lambda = 0$ and said derivative is zero. 
For \eqref{eq:S3KMS}, we can bypass this limitation by a suitable strengthening of \eqref{eq:lipschitz}. 
\begin{remark}
	For the classical Ising and XY models, it is known that just differentiability of the pressure in certain directions (e.g. with respect to a magnetic field as in \eqref{eq:S1KMS}) can be used to conclude the uniqueness of translation-invariant Gibbs states \cite{lebowitz1977coexistence, MMSP}. This approach relies on correlation inequalities which we believe are not currently known for quantum spin systems, nor is it clear to us how such inequalities would pass to the KMS states themselves. 
\end{remark}

\section{Correlation inequalities in the dimer model}
\label{sec dimers}

The proofs of Theorem \ref{thm:dimers-simon-lieb} and Theorem \ref{thm:dimers-MMS} are combinatorial in nature and rely on two variants of the `switching' property of the double dimer model. In its most basic form, this is the observation that the superposition of two dimer coverings induces a partition of the graph into a family of non-intersecting cycles, whose edges alternate between which dimer cover they belong to, and that the joint law is unchanged when `rotating' each cycle. This property has already found various uses \cite{kenyon1996approximating,aizenman2017pfaffian,chandgotia-sheffield-wolfram}. 
		
\begin{figure}[h]
			\centering
			\resizebox{\textwidth}{!}{%
				\includegraphics[]{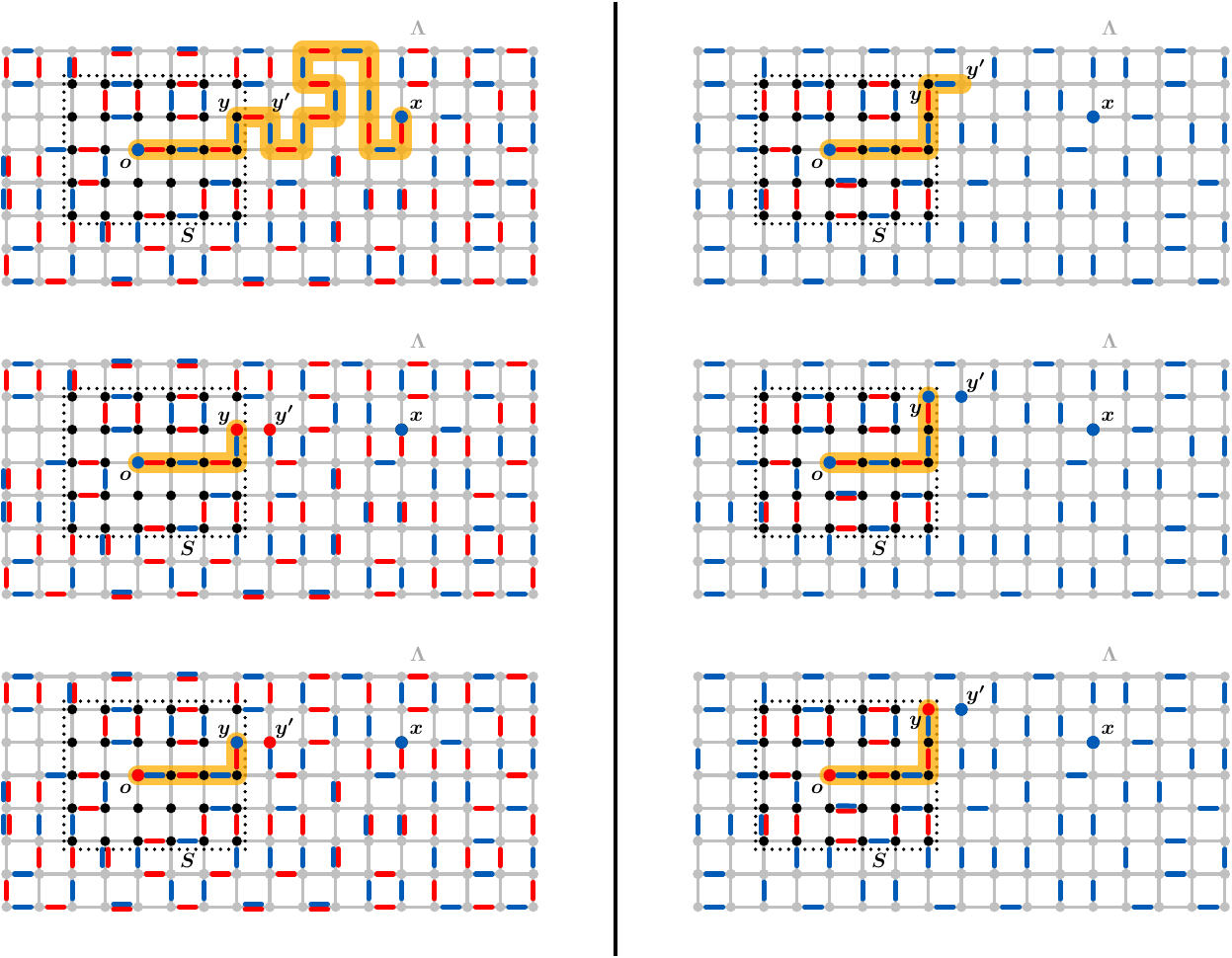}}
			\caption{The steps to prove the Simon--Lieb inequality for the dimer model. On the left hand side, both configurations are on $\Lambda$, whereas on the right hand side, one is on $\Lambda$ and one is on $S$. In both cases, one follows the path from $o$ to $\partial_E S$, deletes the first edge in the path in $\partial_E S$, and then switches the colours of the path between $o$ and $\partial_E S$. On the right, the deleted edge must be a blue edge, whereas one the left it can in general be either colour.}
			\label{fig:simon-lieb-dimers}
		\end{figure}

		\begin{proof}[Proof of Theorem \ref{thm:dimers-simon-lieb}]
			We first prove \eqref{eq:dimers-simon-lieb-2} since it best illustrates all the main ideas. Let $o\in S$ and $x \not\in S$. Multiplying both sides of the inequality by $Z^{\varnothing}_\Lambda \times Z^{\varnothing}_{S}$, we see that it suffices to prove that 
			\be\label{eq:dimers-simon-lieb-working}
			Z_\Lambda^{ \{ o,x \} }
			Z_S^{ \varnothing }
			\le
			\sum_{\substack{y \in S, y' \not\in S \\ y \sim y'}}
			w_{yy'}
			Z_S^{ \{ o,y \} }
			Z_\Lambda^{ \{ y',x \} }.
			\ee
			The strategy is to start with a pair of dimer configurations $(\om_{\rm r}, \om_{\rm b})$ (which we call \emph{red} and \emph{blue} respectively) belonging to $\Om^{\varnothing}_S \times \Om^{ \{ o,x \} }_{\Lambda}$ (and so contributing to the left-hand side of \eqref{eq:dimers-simon-lieb-working}). We then transform it step-by-step through a simple procedure into a term contributing to the right hand side of \eqref{eq:dimers-simon-lieb-working}.
			\\[0.8em]
			\noindent We start by noting that the superposition of $\om_{\rm r}$ and $\om_{\rm b}$ is a multiset of edges which has degree $2$ at every vertex in $S \setminus \{ o \}$ and degree $1$ at $o$ itself (see the right hand side of Figure \ref{fig:simon-lieb-dimers}). Therefore, it necessarily contains a unique path $\gamma$ starting from $o$ and ending on an edge exiting $S$.   
			\\[0.8em]	
			\textbf{Step 1. }Let $yy'$ be the last edge in $\gamma$, with $y \in S$ and $y' \not\in S$, which must of course belong to $\om_{\rm b}$. We define $\om_{\rm b}'$ by deleting the edge $yy'$ from $\om_{\rm b}$ so that\footnote{It is easy to see that none of $o,x,y$ or $y'$ ever coincide with each other. }
			\[
				(\om_{\rm r}, \om_{\rm b}') \in \Om^{ \varnothing }_{S} \times \Om^{ \{ o,x,y,y' \} \ }_{\Lambda}.
			\]
			Of course, we have $w(\om_{\rm r}) w(\om_{\rm b}) = w_{yy'} \times w(\om_{\rm r}) w(\om_{\rm b}')$.
			\\[0.8em]
			\textbf{Step 2. }
			We now transform $(\om_{\rm r},\om_{\rm b}')$ to $(\om_{\rm r}'',\om_{\rm b}'')$ by switching the colour of each edge on the path $\gamma$ (not including $yy'$). We now have
			\[
				(\om_{\rm r}'',\om_{\rm b}'') \in \Om^{\{ o,y \}}_S \times \Om^{ \{ y',x \} }_\Lambda,
			\] 
			and most importantly the `colour swapping' is weight-preserving:
			\begin{equation}\label{eq:weightpreserving}
			w(\om_{\rm r}'') w(\om_{\rm b}'') = w(\om_{\rm r}) w(\om_{\rm b}').
			\end{equation} 
			\\
			\textbf{Step 3. }The map $(\om_{\rm r},\om_{\rm b}) \mapsto (\om_{\rm r}'',\om_{\rm b}'')$ is clearly an injection\footnote{Of course, it is not bijective since for a generic pair $(\om_{\rm r}'',\om_{\rm b}'')$ in the image, the unique path starting from $o$ in their superposition might not exit $S$ via $y$.} 
			\[
				\Om^{\rm d}_S \times\Om^{\{ o,x \}}_{\Lambda} 
			\ \to \ 
			\bigsqcup_{\substack{y \in S, y' \in \Lambda \setminus S \\ y \sim y'}}
		\Om^{ \{ o,y \} }_{S} \times\Om^{ \{ y',x \} }_{\Lambda},
			\] 
			which, together with $w(\om_{\rm r}'')w(\om_{\rm b}'') = w_{yy'}w(\om_{\rm r}) w(\om_{\rm b})$, immediately implies \eqref{eq:dimers-simon-lieb-working}.
			\\[0.8em]
			We now turn our attention to \eqref{eq:dimers-simon-lieb-1}, for which we must of course instead prove
			\be\label{eq:dimers-simon-lieb-working-2}
			Z_\Lambda^{\{ o,x \}}
			Z_{\Lambda'}^{\varnothing}
			\le
			\sum_{\substack{y \in S, y' \not\in S \\ y \sim y'}}
			w_{yy'}
			Z_{\Lambda'}^{ \{ o,y \} } Z_\Lambda^{\{ y',x \} } 
			+ w_{yy'}Z_{\Lambda'}^{ \{ o,y' \} } Z_\Lambda^{ \{ y,x \} }.
			\ee
			The strategy is similar. Let $(\om_{\rm r},\om_{\rm b}) \in \Om^{\rm d}_{{\Lambda'}} \times \Om^{ \{ o,x \} }_{\Lambda}$. This time the superposition of $\om_{\rm r}$ and $\om_{\rm b}$ contains a unique path $\gamma$ from $o$ to $x$. We let $yy'$ be the first edge of $\gamma$ which exits $S$ when starting from $o$, and without loss of generality we take $y \in S$ and $y' \not\in S$. There are two possible scenarios.
			\\[0.8em]
			\noindent\textbf{Case 1. $yy' \in \om_{\rm b}$.} Here, we proceed essentially as before. We first delete $yy'$ from $\om_{\rm b}$ and then swap the colour of each edge belonging to the segment of $\gamma$ from $o$ to $y$, producing a configuration $(\om_{\rm r}'',\om_{\rm b}'')$ belonging to 
			\[
				\Om^{\{ o,y \}}_{{\Lambda'}} \times \Om^{\{ y',x \}}_{\Lambda}.
			\] 

			\noindent\textbf{Case 2. $yy' \in \om_{\rm r}$}. We now we first delete $yy'$ from $\om_{\rm r}$ before again swapping the colour of each edge belonging to the segment of $\gamma$ from $o$ to $y$, producing a configuration $(\om_{\rm r}'',\om_{\rm b}'')$ which now belongs to 
			\[
				\Om^{\{ o,y' \}}_{{\Lambda'}} \times \Om^{\{ y',x \}}_{\Lambda}.
			\] 
			\\
			\noindent In both cases, we clearly have  $w(\om_{\rm r}'')w(\om_{\rm b}'') = w_{yy'}w(\om_{\rm r}) w(\om_{\rm b})$. Thus, \eqref{eq:dimers-simon-lieb-working-2} follows as before where the additional sum as compared to \eqref{eq:dimers-simon-lieb-working} reflects the fact that both Case 1 or Case 2 could in principle occur. 
	\end{proof}

		\begin{figure}[!t]
			\centering
			\resizebox{0.6\textwidth}{!}{%
				\includegraphics[]{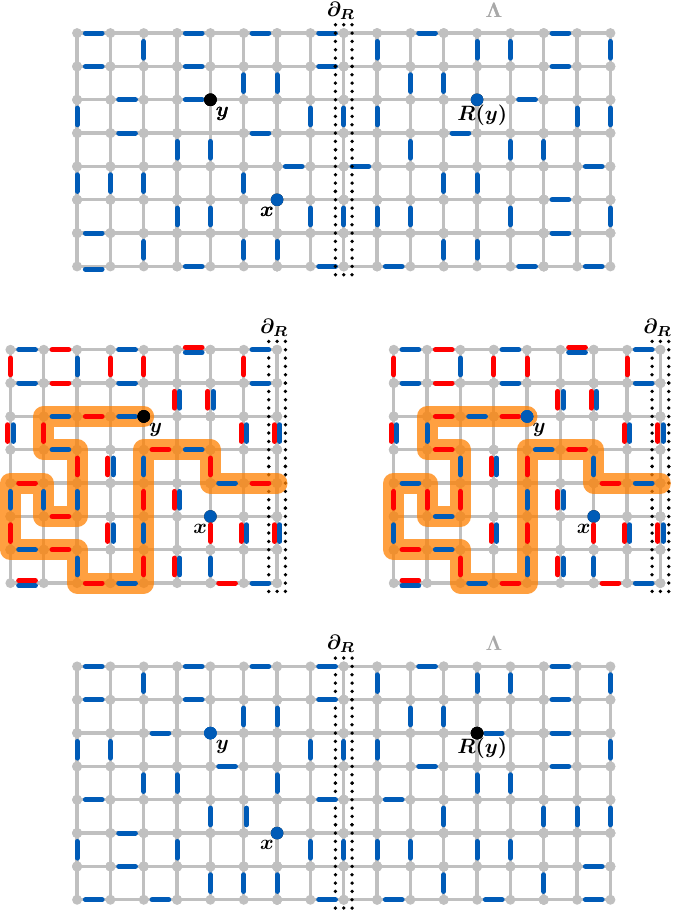}}
			\caption{The steps to prove the Messager Miracle Solé inequality for the dimer model. One dimer configuration is taken on $\Lambda\setminus\{x,R(y)\}$. The right half is reflected in the line of symmetry to produce a double dimer configuration on the left half, which must have a path from $y$ to the line of symmetry (highlighted in yellow; its reflection is highlighted in blue). We colour switch along this path, producing a dimer configuration in $\Lambda\setminus\{x,y\}$.}
			\label{fig:MMS-dimers}
		\end{figure}
		\begin{proof}[Proof of Theorem \ref{thm:dimers-MMS}]
			This proof is similar to that of Theorem \ref{thm:dimers-simon-lieb}, except this time we take one dimer configuration and fold it along the line of reflection. Note that it suffices to prove 
			\be\label{eq:dimers-MMS-working}
			Z_\Lambda^{ \{ x,y \} } \ge Z_\Lambda^{ \{ x,R(y) \} },
			\ee
			whenever $x$ and $y$ lie on the same side of the reflection $R$ and are of different colour. We begin by noting that if $R$ is a reflection through vertices then $y$ and $R(y)$ are of the same colour. 

			Let $\Lambda^+$ be the subgraph induced by all vertices on the same side of the reflection as $x$ and those vertices in $\partial_R$. We set $\Lambda^- = R(\Lambda^+)$. Given a dimer configuration $\om \in \Om^{\{ x,R(y) \}}_\Lambda$ we can decompose it as $(\om_{+},\om_{-})$ where we set
			\[
				\om_+ = \om|_{\Lambda^+} \quad \text{ and } \quad \om_{-} = R^{-1}( \om|_{\Lambda^-}).
			\] 
			We note that there exists disjoint subsets $A,B \subset \partial_R$ (depending on $\om$) such that
			\[
				\om_+ \in \Om_{\Lambda^+}^{\{ x \} \cup A} \quad \text{ and } \quad \om_- \in \Om_{\Lambda^-}^{\{ y \} \cup (\partial_R \setminus B)}.
			\] 
			Indeed, each vertex $v \in \partial_R$ is either paired in $\om$ with a vertex in $\Lambda^+$ and so belongs to $B$, a vertex in $\Lambda^-$ and so belongs to $A$, or paired with another vertex of $\partial_R$ and so belongs to neither (in which case the edge belongs to both $\om_+$ and $\om_-$). See Figure \ref{fig:MMS-dimers}. Finally, using the fact that $R$ is weight-preserving, we can write
			\begin{equation}\label{eq:MMSweight}
			w(\om) = w(\om_+) \times w(\om_-) \times 1 / w(\om_+ \cap \om_-).
			\end{equation} 
			\\[0.8em]
			\noindent The superposition of $\om_+$ and $\om_-$ is a multiset of edges in $\Lambda^+$ which has degree $1$ at the vertices $x$ and $y$, degree $2$ at every other vertex in $\Lambda^- \setminus \partial_R $, and degree either $2$ or $1$ at every vertex in $\partial_R$. The superposition therefore contains a unique path $\gamma$ starting at $y$ and ending at another vertex which must belong to the set $\{ x \} \cup \partial_R$. 
			\\[0.8em]
			\noindent\textbf{Step 1. }We must first argue, relying crucially on the bipartiteness of $\Lambda$, that the endpoint of $\gamma$ cannot be $x$. Each edge of $\gamma$ belongs to exactly one of $\om_+$ and $\om_-$ and to which must alternate as we traverse the path from $y$. Similarly the colour of the vertices (i.e. black or white) must naturally alternate along $\gamma$. Supposing that $\gamma$ does indeed end at $x$, the first and last edge would belong to $\om_+$ and $\om_-$ respectively yet the two endpoints are of different colour, which is clearly a contradiction.
			\\[0.8em]
			\noindent\textbf{Step 2. } We may now proceed similar to in the proof of Theorem \ref{thm:dimers-simon-lieb}. Let $z \in \partial_R$ be the endpoint of $\gamma$. We swap the `sign' of each edge in $\gamma$, that is, we set $(\om_+',\om_-') = (\om_+ \triangle \gamma, \om_- \triangle \gamma)$
			so that 
			\[
				(\om_+',\om_-') \in \Om_{\Lambda^+}^{ \{ x,y \} \cup (A \triangle \{ z \})} \times \Om_{\Lambda^-}^{ B \triangle \{ z \}}.
			\] 
			This transformation leaves $\om_+ \cap \om_-$ unchanged and so preserves the weight in \eqref{eq:MMSweight}. 
			\\[0.8em]
			\noindent\textbf{Step 3. }We now \emph{unfold} the dimer configuration $(\om_+',\om_-')$. Technically, we define $\om' = \om_+ \cup R( \om_-) $ for which it is easy to see that
			\[
				\om' \in \Om_{\Lambda}^{\{ x,y \} }. 
			\]
			The weight-preserving transformation $\om \mapsto \om'$ is an injective map from $\Om_\Lambda^{\{ x,Ry \}}$ to $\Om_{\Lambda}^{\{ x,y \}}$,\footnote{In fact it is an involution to the subset of the image where the path starting from $\gamma$ in the folded configuration ends on $\partial_R$.} thereby proving \eqref{eq:dimers-MMS-working}.
			
		\end{proof}

		We now turn to our final correlation inequality for the dimer model which will be used in Section~\ref{sec KMS}: an analogue of the Lebowitz inequality for dimer models. It concerns higher-order monomer correlation functions, defined by $\tilde{Z}^{\rm d}_{\L}(A) = Z^A_\L / Z^{\varnothing}_\L$ for any $A \subset \L$. 
		\begin{lemma}\label{lemma:dimerlebowitz}
			Let $\L$ be any graph with $A \subset \L$ and $B \subset \L$ disjoint. Then,
			\[
			\tilde{Z}^{\rm d}_{\L}(A \cup B) \leq \tilde{Z}^{\rm d}_{\L}(A) \tilde{Z}^{\rm d}_{\L}(B) + \sum_{\substack{x \in A \\ y \in B}} \tilde{Z}_\L^{\rm d}(x,y) \tilde{Z}^{\rm d}_\L((A \cup B) \setminus \left\{ x,y \right\} ).
			\] 
		\end{lemma}
		\begin{proof}
			The argument is a (simpler) version of the switching considerations above so we will be fairly brief. Let $\om_{\rm r} \in \Om_\L^{A \cup B}$ and $\om_{\rm b} \in \Om_{\L}^{\varnothing}$. The superposition induces a pairing of the vertices of $A$ and $B$. There are two options:
			\begin{itemize}
				\item If each vertex of $A$ is paired with another vertex of $A$, then we can `swap' the dimers along each of these pairing paths and produce the correlation
					\begin{equation}
			\tilde{Z}^{\rm d}_{\L}(A) \tilde{Z}^{\rm d}_{\L}(B).	
					\end{equation} 
				\item If not, there is some vertex $x \in A$ which is paired to a vertex $y \in B$. Swapping the dimers along just this path produces the correlation
					\[		
			\tilde{Z}_\L^{\rm d}(x,y) \tilde{Z}_{\rm d}((A \cup B) \setminus \left\{ x,y \right\} ).
					\] 
			\end{itemize}
		\end{proof}
		
		\section{Probabilistic representations of the quantum XY model}\label{sec:quantum-reps-proofs}
		\label{sec quantum XY}
		In this section we introduce the alternating random current model in full generality and prove that it indeed describes correlations in the quantum XY model. We caution the reader that, as compared to Section \ref{subsec:ARC}, when $K \neq 0$ the model has arrows which are `outgoing' or `incoming' at both ends. 

		We have two sets of parameters, $J_{xy} = J_{yx}$ and $K_{xy} = K_{yx}$, for all $x,y \in \Lambda$. 

		Note we relabel the Ising configurations $\{+1,-1\}^{\Lambda}$ in the definition of the quantum spins by replacing $+1$ with $\uparrow$ and $-1$ with $\downarrow$.

		\subsection{The alternating random current representation of the quantum XY model}
		\label{sec XY rep}
		
		An {\it arrow} $a$ is an unordered pair $(x,\zeta)(y,\zeta')$ where $x \sim y$ and $\zeta,\zeta' \in \left\{ \pm  \right\}$. The two signs correspond to whether the `incoming' or `outgoing' at its two endpoints. More precisely, there are four different kinds of arrows on a given edge:
		\begin{center}
			$++ = \bullet \!\! \vartriangleright$---$\vartriangleleft \!\! \bullet$ \qquad $+- = \bullet \!\! \vartriangleright$---$\blacktriangleright \!\! \bullet$ \qquad $-+ = \bullet \!\! \blacktriangleleft$---$\vartriangleleft \!\! \bullet$ \qquad $-- = \bullet \!\! \blacktriangleleft$---$\blacktriangleright \!\! \bullet$
		\end{center}
		where the symbol at each endpoint reflects whether the arrow is ``incoming" (--$\blacktriangleright$) or ``outgoing" ($ \vartriangleright$--). 
		A {\it space-time arrow} is a pair $(a,t)$ where $a$ is an arrow and $t \in [0,1)$ (note that the time direction is periodic).  Let $\P^{\rm PP}$ be the Poisson process of rate 1 on the space of space-time arrows, that is, on $E\times [0,1) \times\{++,+-,-+,--\}$. Given a configuration $\n \sim \P^{\rm PP}$, i.e. a set of space-time arrows, we say that $\n$ is \emph{alternating} if
		\begin{itemize}
			\item (Alternating) At each site $x \in \Lambda$, the incoming and outgoing symbols alternate in time.
		\end{itemize}
		Clearly, the alternating condition at a site only depends on the cyclic ordering of the incident arrows at that the site. To each configuration $\n \in \left\{ \text{alternating} \right\} $ we introduce the following notation:
		\begin{itemize}
			\item For $x \sim y$, we let $\n_{xy}^{+}$ (resp. $\n_{xy}^-$) be the set of space-time arrows between $x$ and $y$ of type $+-$ or $-+$ (resp. type $++$ or $--$), and in particular $|n_{xy}^{\pm}|$ is the number of such arrows. 
		\end{itemize}
		Given a space-time point $(x,t)$ consider the arrow in $\n$ directly after (say $(x,\zeta_1)(y_1,\zeta'_1)$) and before (say $(x,\zeta_2)(y_2,\zeta'_2)$). Note that by the alternating condition we must have $\zeta_1 \zeta_2 = -$. We set 
		\begin{equation}\label{eq:extendn}
		\n_x(t) = \begin{cases}
			+=\ \uparrow \quad &\text{ if } \zeta_1 = + \text{ and } \zeta_2 = -\\
			-=\ \downarrow \quad &\text{ if } \zeta_1 = - \text{ and } \zeta_1 = +
		\end{cases},
		\end{equation} 
		thereby defining a piecewise constant map $\n_x : [0,1) \to \left\{ \pm 1 \right\}=\{\uparrow,\downarrow\}$ which changes sign at each arrow incident to $x$. Actually, this definition is only well defined at non-isolated vertices (i.e. those with incident arrows), and to any isolated vertices $y$ we choose (independently for each) a uniform random sign which we set $\n_y(t)$ to be equal to for all $t \in [0,1)$. 
		\\[1em]
		\noindent Note that one can deterministically recover $\n$ from the family $(\n_x)_{x \in \Lambda}$ but due to the isolated vertices, the data $(\n_x)_{x \in \Lambda}$ contains strictly more information than $\n$ itself. These signs can be considered as directing the intervals themselves, either up $\uparrow$ or down $\downarrow$, as shown in Figure \ref{fig:currents}, and therefore the entire current $\n$ can now be considered as a \emph{flow}.  
		
		\begin{definition}[The alternating random current] The probability measure $\P_\L^{\rm ARC} = \P^{\rm ARC}_{\L,J,K,h}$ is defined relative to $\P^{\rm PP}$ as
			\begin{equation}\label{eq:ARCdef}
			\begin{split}
				\dd \P_\L^{\rm ARC}(\n) =  \frac{\i(\n \text{ alternating})}{Z^{\rm ARC}_\Lambda} &\times \prod_{x \in \iota(\n)} 2\cosh h_x \times \prod_{x \sim y} J_{xy}^{|\n_{xy}^{+}|} K_{xy}^{|\n_{xy}^{-}|} \\
				&\times \exp\Big(\sum_{x \in \Lambda \setminus \iota(\n)} h_x \int_0^1 \n_x(t) \,\dd t\Big) \times \dd\P^{\rm PP}(\n),
			\end{split}
			\end{equation} 
			where $\iota(\n)$ is the set of isolated vertices of $\n$.
		\end{definition}
		If $K \equiv 0$ then this means that $\P_\L^{\rm ARC}$ is only supported on currents with no $++$ or $--$ type arrows. 
		The normalisation factor here is 
		\[
			Z^{\rm ARC} = \mathbb{E}^{\rm PP}_\L \left[ \i(\n \text{ alternating}) \times \prod_{x\in\iota(\n)}2\cosh h_x \times \prod_{x \sim y} J_{xy}^{|\n_{xy}^+|} K_{xy}^{|\n_{xy}^-|} \times \exp\Big(\sum_{x \in \Lambda\setminus\iota(\n)} h_x \int_0^1 \n_x(t) \, \dd t\Big) \right].
		\] 
		\\[1em]
		\noindent Let $\Xi = (\Xi^+,\Xi^-)$ where
\[
		\Xi^+ = \{ s^\bullet(x_1,t_1),\ldots,s^\bullet(x_k,t_k) \} \quad \text{ and } \quad \Xi^- = \{ s^\circ(y_1,s_1),\ldots,s^\circ(y_k,s_k) \}
\] 
are two collection of space-time points we refer to as \emph{sources} and \emph{sinks} respectively. 
We say that $\n$ (which a.s. has no arrow with time-coordinate coinciding with any of $t_1,\ldots,t_k,s_1,\ldots,s_k$) is 
\begin{itemize}
	\item $\Xi$\emph{-alternating} if for each $x \in \Lambda$ the incoming and outcoming arrows incident to $x$ alternate except for the fact that two arrows directly above and below a source $(x,t)$ (resp. a sink $(y,s)$) are both outgoing (resp. incoming). 
\end{itemize}
This condition is best pictured, see Figure \ref{fig:currents_sources}.
		To an $\Xi$-alternating current we define the signs $\n_x(t)$ as before, except for the fact $\n_x$ is set to be $-$ (resp. $+$) in the interval directly below and $+$ (resp. $-$) in the interval directly above a source (resp. sink). 
		\\[1em]
		\noindent We define the probability measure $\P^{\rm ARC, \Xi}$ exactly as in \eqref{eq:ARCdef} except for the event $\left\{ \text{ alternating} \right\}$ replaced with $\left\{ \Xi\text{-alternating} \right\}$, and also define
		\be
		\begin{split}
			Z^{\rm ARC}(\Xi) = 
			\mathbb{E}^{\rm PP}_\L \biggl[ \i(\n \in \{\Xi\text{-alternating}\}) &\times \prod_{x\in\iota(\n)}2\cosh h_x \times \prod_{x \sim y} J_{xy}^{|\n_{xy}^+|} K_{xy}^{|\n_{xy}^-|} \\
			&\times \exp\Bigl( \sum_{x \in \Lambda\setminus\iota(\n)} h_x \int_0^1 \n_x(t) \, \dd t \Bigr) \biggr].
		\end{split}
		\ee
		We can now state the link between the alternating random current and quantum XY model.
		\begin{theorem}
		\label{thm arrow repr}
			The alternating current model is a probabilistic representation of the quantum XY model in the sense that
			\begin{itemize}
				\item[(a)] $Z^{\rm XY}_\Lambda = Z_\Lambda^{\rm ARC}$.
				\item[(b)] $\displaystyle 
				\langle \sigma_x\scr+(t) \sigma_y\scr-(s) \rangle_\Lambda^{\rm XY} 
				= \frac{Z_\Lambda^{\rm ARC}(\bss^\bullet(x,t),\bss^\circ(y,s))}{Z_\Lambda^{\rm ARC}}$.
				\item[(c)] $\displaystyle 
				\langle \sigma_x\scr+(t) \sigma_y\scr+(s) \rangle_\Lambda^{\rm XY} 
				= \frac{Z_\Lambda^{\rm ARC}(\bss^\circ(x,t),\bss^\circ(y,s))}{Z_\Lambda^{\rm ARC}}$.
			\end{itemize}
		\end{theorem}
		\noindent Higher-order correlations introduce a slight subtlety.  
		We consider the time-ordering operator $\mathcal{T}$ so that if $x_1,\ldots,x_k \in \Lambda$, $\eps_1,\ldots,\eps_k \in \left\{ 1,2,3,-,+ \right\}$ and $t_1,\ldots,t_k \in [0,1)$ (assumed to be all distinct) then 
		\[
			\mathcal{T}(\sigma_{x_1}^{\eps_1}(t_1)\ldots\sigma_{x_k}^{\eps_k}(t_k)) = \sigma_{x_{\sigma_1}}^{\eps_{\sigma_1}}(t_{\sigma_1}) \ldots \sigma_{x_{\sigma_k}}^{\eps_{\sigma_k}}(t_{\sigma_k}),
		\] 
		where $\sigma$ is the unique permutation such that $t_{\sigma_1} \leq \ldots \leq t_{\sigma_k}$. For $k \geq 3$, it is these time-ordered correlations which can be expressed in terms of the alternating random current, i.e. we have 
		\begin{equation}\label{eq:multipoint}
			\langle \mathcal{T}(\sigma_{x_1}^{\eps_1}(t_1)\ldots \sigma_{x_k}^{\eps_k}(t_k)) \rangle_{\Lambda}^{\rm XY} = \frac{Z^{\rm ARC}(s^{\eps_1}(x_1,t_1),\ldots,s^{\eps_k}(x_k,t_k))}{Z^{\rm ARC}_\Lambda},
		\end{equation} 
		where $\eps_1,\ldots,\eps_k \in \left\{ -,+ \right\}$ and $t_1 \leq \ldots \leq t_k$, and we use the notation $s^+ = s^\bullet$ and $s^- = s^\circ$. 
		\bfig
		\begin{center}
			\includegraphics[width=14.5cm]{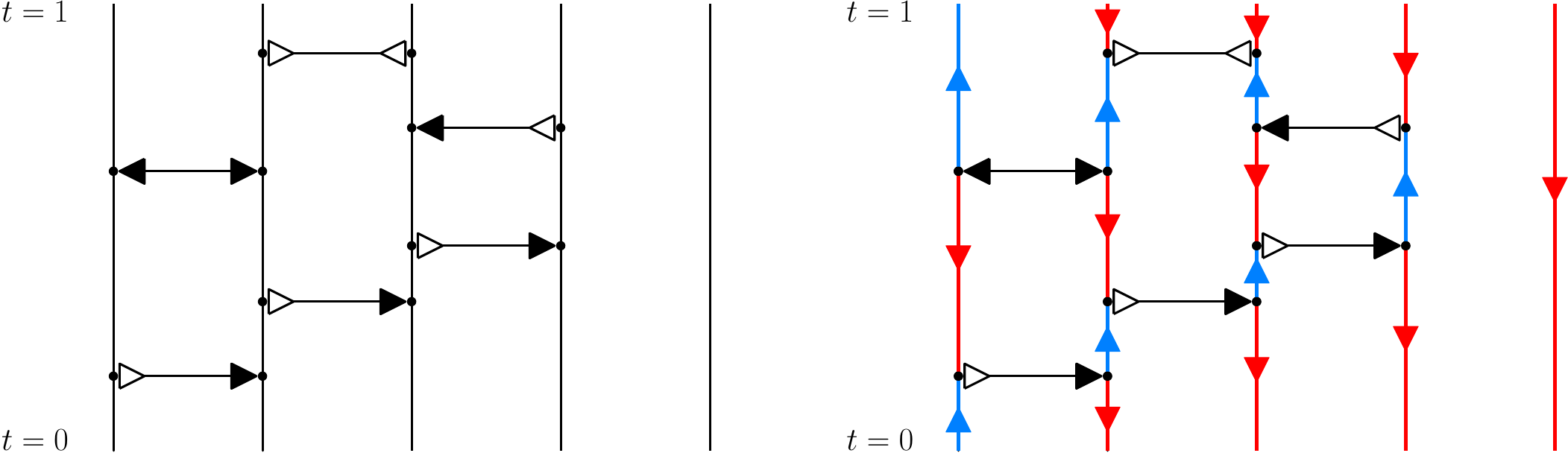}
		\end{center}
		\caption{Illustration of an alternating current. On the left, the alternating condition is satisfied by a set $A$ of space-time arrows. Here the graph is the linear graph with 5 vertices, and the time interval $[0,1)$ is periodic. The vertical arrows in blue and red on the right hand side indicate $\eta$.}
		\label{fig:currents}
		\efig

		\bfig
		\begin{center}
			\includegraphics[width=14.5cm]{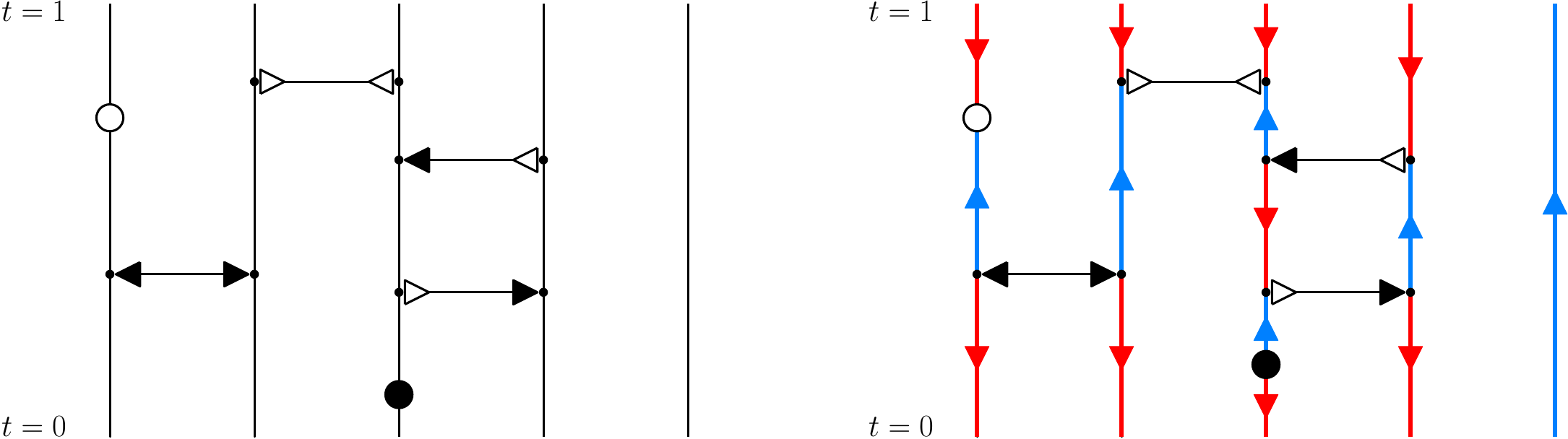}
		\end{center}
		\caption{Illustration of an alternating current with a source and a sink.}
		\label{fig:currents_sources}
		\efig
		
		\noindent Our current representation appeared in the special case $K_{x,y}\equiv0$, $h_x\equiv0$ and $\Lambda=\{-L+1,\dots,L\}$ one-dimensional in work of the third author \cite{ryan2026spin} as a special case of a space-time six-vertex model.

		\begin{proof}
			The Duhamel formula for the exponential of a sum of matrices can be written as
			\be
			\label{Duhamel}
			\e{A+B} = \sum_{k\geq0} \frac1{k!} \int_0^1 \dd t_1 \dots \int_0^1 \dd t_k A(t_{\sigma(1)}) \ldots A(t_{\sigma(k)})\exp(B) 
			\ee
			where $A(t) = \exp(tB)A\exp(-tB)$ and $\sigma$ is the permutation of $(1,\dots,k)$ such that $t_{\sigma(1)} < \dots < t_{\sigma(k)}$. We apply the above with 
			\[
				A = \sum_{x \sim y} \sum_{\zeta,\zeta' \in \left\{ \pm \right\}} J^{\zeta\zeta'} \sigma_x\scr{\zeta}\sigma_y\scr{\zeta'} \quad \text{ and }\quad  B = \sum_{x \in \Lambda} h_x \sigma\scr3_x,
			\] 
			so that $-H^{\rm XY}_\Lambda = A + B$, and where we write $J^-_{xy} = J_{xy}$ and $J^+_{xy} = K_{xy}$. 
			Recall that $\sigma\scr3$ are diagonal operators in the Ising basis $\Om_\L=\{+1,-1\}^\Lambda$ and so we can write $A(t)$ as 
			\[
				A(t) = \sum_{x \sim y} \sum_{\zeta, \zeta' \in \left\{ \pm \right\}} \exp\big( 2t\zeta h_x + 2t\zeta' h_y \big) J^{\zeta \zeta'} \sigma\scr{\zeta}_x\sigma\scr{\zeta'}_y,
			\] 
			which can be thought of as a sum over all the possible space-time arrows at the time-coordinate $t$. Therefore an expression of the form $A(t_{\sigma(1)}) \ldots A(t_{\sigma(k)}) \exp(B)$ can be expanded as a sum 
			\[
				\exp(B) A(t_{\sigma(1)}) \ldots A(t_{\sigma(k)}) \exp(B) = \sum_{\substack{(x_1,\zeta_1)(y_1,\zeta'_1) \\ \ldots \\ (x_k,\zeta_k)(y_k,\zeta'_k)}} (\ldots). 
			\] 			
			We will interpret each term of this expansion as a current $\n$ by representing the term $(x_i,\zeta_i)(y_i,\zeta'_i))$ as a space-time arrow $(x_i,\zeta_i)(y_i,\zeta'_i)$ at time $t = t_{\sigma(i)}$. 
			Finally using \eqref{Duhamel} we have
			\begin{equation}\label{eq:bigexp}
				Z^{\rm XY}_{\Lambda} = \sum_{k \geq 0}\frac{1}{k!} \int_0^1 \dd t_1 \ldots \int_0^1 \dd t_k \sum_{\substack{(x_1,\zeta_1)(y_1,\zeta'_1) \\ \ldots \\ (x_k,\zeta_k)(y_k,\zeta'_k)}} \big( \prod_{i=1}^kJ_{x_iy_i}^{\zeta_i'\zeta'_i} \exp(I(\n)) \big)\Tr \mathcal{O}(\n)\exp(B). 
			\end{equation}
			We now make the following observations about \eqref{eq:bigexp}:
			\begin{enumerate}
				\item The product
					\begin{equation}\label{eq:sigmaexp}
						\mathcal{O}(\n) =  \sigma\scr{\zeta_1}_{x_1}\sigma\scr{\zeta'_1}_{y_1}\ldots\sigma\scr{\zeta_k}_{x_k}\sigma\scr{\zeta'_k}_{y_k}
					\end{equation} 
					has all diagonal entries vanishing if and only if the associated current $\n$ is not alternating. Recall that $\iota(\n)$ is the set of isolated vertices of $\n$, so $\Lambda\setminus\iota(\n)$ are exactly those $x_i$ and $y_i$ appearing in \eqref{eq:sigmaexp}.
                    If the current is alternating then $\eqref{eq:sigmaexp}$ is diagonal and given by
					\[
						\big( 2 \big)^{|\iota(\n)|} \bigotimes_{x \in \L\setminus\iota(\n)} \sigma\scr{\n_x(0)}\sigma\scr{-\n_x(0)}\otimes \bigotimes_{x \in \iota(\n)} \i.
					\]
					This is because of the collapsing $\sigma\scr{+}_x\sigma\scr{-}_x\ldots\sigma\scr{+}_x\sigma\scr{-}_x = \sigma\scr{+}_x\sigma\scr{-}_x$ and similarly for the reversed signs.
					Thus, the trace when combined with $\exp(B)$ is given by
					\begin{equation}\label{eq:tracecalc}
						\Tr \mathcal{O}(\n)\exp(B) = \i(\n \in \left\{ \text{alternating} \right\}) \times \prod_{x \in \L \setminus \iota(\n)} \exp(h_x \n_x(0)) \prod_{x \in \iota(\n)} 2\cosh(h_x).
					\end{equation} 
				\item The prefactor in \eqref{eq:bigexp} is given by the product of 
					\begin{equation}\label{eq:faccalc}
						\prod_i^k J_{x_iy_i}^{\zeta_i\zeta'_i} = \prod_{x \sim y} J_{xy}^{|\n_{xy}^+|} K_{xy}^{|\n_{xy}^-|} 
					\end{equation} 
					and $I(\n) = 2\sum_{i=1}^{k} t_{\sigma(i)}( \zeta_{i} h_{x_i}  + \zeta'_{i} h_{y_i}).$ This last expression can rewritten as 
					\begin{equation}\label{eq:faccalc2} 
						I(\n) = 2\sum_{i=1}^{k} t_{\sigma(i)}( \zeta_{i} h_{x_i}  + \zeta'_{i} h_{y_i}) = \sum_{x \in \L \setminus \iota(\n)} h_x \int_0^1 (\n_x(t) - \n_0(t))\,\dd t,
					\end{equation} 
					where we used the extension of $\n$ defined in \eqref{eq:extendn}.
			\end{enumerate}
			Multiplying \eqref{eq:tracecalc},\eqref{eq:faccalc} and \eqref{eq:faccalc2} we obtain the weight
			\[
				\i(\n \in \left\{ \text{alternating} \right\}) 2^{|\iota(\n)|} \times \prod_{x \sim y}J_{xy}^{|\n_{xy}^+|}K_{xy}^{|\n_{xy}^-|} \times \exp\Big(\sum_{x \in N} h_x \int_0^1 \n_x(t) \, \dd t\Big) \times \prod_{x \in \iota(\n)} \cosh h_x.
			\] 
			This is exactly the same weight appearing in \eqref{eq:ARCdef}, with the factor $2\cosh(h_x)$ representing the two possible orientations at isolated vertices. 
			This proves the first part of the theorem. 
			\\[1em]
			\noindent We now sketch the adaptation to proving \eqref{eq:multipoint} which is more general than the latter two parts of the Theorem and mostly an exercise in notation. Let 
			\[
				\eta = \sigma\scr{\eps_1}_{x'_1}(t'_1)\ldots\sigma\scr{\eps_n}_{x'_n}(t'_n),
			\] 
			where $x'_1,\ldots,x'_n \in \Lambda$ and $t'_1,\ldots,t'_n \in [0,1)$. We can then expand (using again the Duhamel expansion)
			\[
				\mathcal{T}(\eta) \exp(-H^{\rm XY}_{\Lambda}) = \sum_{k \geq 0} \frac{1}{k!}\int_0^1\dd t_1 \ldots \int_0^1 \dd t_k \mathcal{T}(\sigma\scr{\zeta_1}_{x_1}(t'_1),\ldots,\sigma\scr{\zeta_n}_{x_n}(t'_n),A(t_1),\ldots,A(t_k)) \exp(B).
			\] 
			This can be expanded exactly as in \eqref{eq:bigexp}, with the only change that we must modify the definition $\mathcal{O}(\n) \to \mathcal{O}^\eta(\n)$ to
			\[
				\mathcal{O}^\eta(\n) = \bigotimes_{x \in \L\setminus\iota(\n)} \mathcal{O}_x^\eta(\n) \otimes \bigotimes_{x \in \iota(\n)} \i
			\]
			where 
			\[
				\mathcal{O}_x^\eta(\n) = \mathcal{T}( \sigma\scr{\zeta_{i_1}}(t_{i_1}) \ldots \sigma\scr{\zeta_{i_\ell}}(t_{i_\ell}) \sigma\scr{\eta_{j_1}}(t'_{j_1}) \ldots \sigma\scr{\eta_{j_m}}_x(t'_{j_m})).
			\] 
			Here $(x,\zeta_{i_1})(y_{i_1},\zeta'_{i_1}),\ldots,(x,\zeta_{i_\ell})(y_{i_\ell},\zeta'_{i_\ell})$ are the arrows in $\n$ incident to $x$ and $j_1,\ldots,j_m $ are the indices $1 \leq j \leq n$ for which $x'_{j} = x$. The important point is that we have
			\[
				\Tr \mathcal{O}^\eta(\n)\exp(B) =  \i(\n \in \left\{ \Xi\text{-alternating} \right\}) \times \exp\Big(\sum_{x \in \L \setminus \iota(\n)} h_x \n_x(0)\Big) \times \prod_{x \in \iota(\n) } 2\cosh h_x.
			\]
			The rest of the argument remains the same. 
		\end{proof}

		\subsection{Dimers and the quantum XY model}
		\label{sec XY dimers}
		
		The key observation is that the alternating random current model can be recast as a dimer model (in a continuum limit). The apparently cumbersome alternating condition becomes natural from this point of view.
		\\[0.8em]
		\noindent Let $n \geq 1$. We consider the graph $\Lambda\scr{n}$ with vertex set
		\be
		{\Lambda^{(n)}} = \Lambda \times \Z_{2n} = \Lambda \times \{ 0, 1, \dots, 2n-1 \}.
		\ee
		The second coordinate is always considered modulo $2n$. The edge set of $\Lambda$ is given by
		\[
			(x,i) \sim (y,j) \quad \text{ for $x \sim y$ and $i - j \in \left\{ 0,\pm 1 \right\} \mod 2n$},
		\] 
		together with `vertical' edges $(x,i) \sim (x,i \pm 1)$. 
		We need to choose a `colouring' $c : \Lambda^{(\n)} \to \left\{ \pm 1 \right\}$ (represented as black and white in Figures \ref{fig dimers arrows} and \ref{fig dimers arrows two}) so that $c_{(x,i)} = -c_{(x,i+1)}$ for all $x \in \Lambda$ and $i \in \Z_{2n}$. There are $|\Lambda|$ choices of such a colouring but the exact choice will mostly play no role other than when $K \equiv 0$.   
		\\[1em]
		\noindent We now assign weights $w$ to the edges of $\Lambda_n$ as follows:
		\begin{align}\label{eq:weightdef}
			w((x,i),(y,i)) &= J^{c_{(x,i)}c_{(y,i)}}_{xy} / n \\ 
		w((x,i),(y,i\pm1)) &= \frac{1}{2} J^{c_{(x,i)}c_{(y,i \pm 1)}}_{xy} / n \\
		w((x,i),(x,i \pm 1)) &= \exp(\pm c_{(x,i)} h_x / n),
		\end{align} 
		for all $x,y \in \Lambda$ with $x \sim y$.
		Here we use again the convention that $J^-_{xy} = J_{xy}$ and $J^+_{xy} = K_{xy}$. The factor $\frac{1}{2}$ in \eqref{eq:weightdef} is due to the `diagonal' edges being twice as numerous as the `horizontal' edges. Going forward, we consider the dimer model on $\Lambda^{(n)}$ with the family of weights \eqref{eq:weightdef}.

		\begin{remark}\label{remark:bipartite}
			Suppose that $K \equiv 0$. Then, no matter our choice of colouring the graph $\Lambda^{(n)}$ (with only those edges assigned non-zero weight in \eqref{eq:weightdef}) is bipartite. This is important in transferring the MMS inequality from the dimer model to the quantum XY model.
		\end{remark}

		\begin{remark}There are two natural choices of colourings:
			\begin{itemize}
				\item If $\L$ is bipartite then we can choose $c$ such that $c(x,i) = -c(y,i)$ for $x \sim y$. If $\L$ is one-dimensional this leads to $\L\scr{n}$ being a piece of the standard planar square lattice (shown in Figure \ref{fig dimers arrows}).
				\item  In general, one can always choose $c$ so that $c_{(x,i)} = c_{(y,i)}$ for all $x,y \in \Lambda$ (shown in Figure~\ref{fig dimers arrows two}). This results in the `diagonal' edges between $x$ and $y$ always having weight $J_{xy}/2$ and the `horizontal' edges always having weight $K_{xy}$. 
			\end{itemize}
		\end{remark}

		\noindent Let $\om\scr{n} \in \Om\scr{n}_{\L\scr{n}}$ be a dimer configuration on $\L\scr{n}$. We construct a current $\n = \n(\om\scr{n})$ by the following procedure:
		\begin{itemize}
			\item Let $x \sim y$ and suppose an edge of $\L\scr{n}$, $(x,i)(y,j)$ belongs to $\om\scr{n}$. Then, we add the space-time arrow $(x,\zeta)(y,\zeta')$ with
				\[
					\zeta = c_{(x,i)} \quad \text{ and } \quad \zeta' = c_{(y,j)}
				\] 
				at the time coordinate $t = (i+j) / (4n)$ to $\n(\om\scr{n})$. 
		\end{itemize}
		We claim that the current $\n(\om\scr{n})$ is \emph{alternating}. This observation is due to the fact that on any vertical stretch of $\{x\} \times \Z_{2n}$ with no incident `horizontal' dimers in $\om\scr{n}$, the dimers fall into one of two lock-step patterns, where either exactly those edges $(x,i)(x,i+1)$ with $i$ even belong to $\om\scr{n}$ or exactly those with $i$ odd.
		The signed-process $\n(\om\scr{n})_{x} : [0,1)  \to \left\{ \pm \right\}$ is simply defined in terms of the arrangement of the vertical dimers. Indeed, for almost all $t \in [0,1)$,  
	\begin{equation}\label{eq:dimersign}
		\{(x,i),(x,i+1)\} \in \om\scr{n} \iff \n_x(t) = c_{(x,i)} \quad \text{ where $i =  \left\lfloor 2nt \right\rfloor/(2n)$.}
	\end{equation}
	Configurations on $\L\scr{n}$ with monomers at the vertices
	\[
		\Xi\scr{n} = \left\{ (x_1,i_1), \ldots, (x_k,i_k) \right\} 
	\] 
	map instead to alternating currents $\n$ with sources (resp. sinks) at the space-time points $(x_j,t_j)$ with $c_{(x_j,i_j)} = +1$ (resp. $c_{(x_j,i_j)} = -1$) and $t_j = {i_j} / (2n)$ for each $1 \leq j \leq k$.
		\begin{theorem}
		\label{thm dimer rep XY}
			We have
			\[
					Z^{\rm XY}_{\L} = \displaystyle Z_\Lambda^{\rm ARC} = \lim_{n\to\infty} Z_{{\Lambda^{(n)}}}^{\varnothing}.
			\] 
			Furthermore, for $x,y \in \Lambda$, $\zeta,\zeta' \in \left\{ \pm \right\}$ and $0 \leq t,s \leq 1$ 
			\[
				\langle \sigma_x\scr{\zeta}(t) \sigma_y\scr{\zeta'}(s) \rangle_{\Lambda}^{\rm XY} = \lim_{n \to \infty} \tilde{Z}_{\Lambda\scr{n}}^{\rm d}\big( (x,i\scr{n}), (y,j\scr{n}) \big),
			\] 
			where $i\scr{n}$ and $j\scr{n}$ are the closest integers $i$ and $j$ to $2nt$ and $2ns$ with $c_{(x,i)} = \zeta$ and $c_{(y,j)} = \zeta'$ respectively.
		\end{theorem}
		\begin{proof}
			We start by reinterpreting the weight $w(\om\scr{n})$ for a configuration $\om \in \Om_{\L\scr{n}}$ in terms of $\n = \n(\om\scr{n})$. We work under the assumption that 
			\begin{equation}\label{eq:limitass}
				|\n| / n = \sum_{x \sim y} \frac{|\n_{xy}^+| + |\n_{xy}^-|}{n} \to 0 \quad \text{ as } n \to \infty,
			\end{equation} 
			which we justify later. We need to define $c_{xy} = c_{(x,i)} \times c_{(y,i)} \in \left\{ \pm 1 \right\} $ (independent of $i \in \Z_{2n}$) for each $x \sim y$.
			First of all, the product of the horizontal weights is
			\[
				\prod_{\substack{(x,i) \sim (y,j) \\ (x,i)(y,j) \in \om\scr{n}}} w((x,i),(y,j)) = (\frac{1}{n})^{|\n^{c_{xy}}_{xy}|} (\frac{1}{2n})^{|\n^-_{xy}|} \times \prod_{x \sim y} J_{xy}^{|\n^+_{xy}|} K_{xy}^{|\n^-_{xy}|}.
			\] 
			Using \eqref{eq:dimersign} the product of the horizontal weights at a fixed vertex $x \in \Lambda$ is given by
			\[
				\prod_{\substack{(x,i)(x,i+1) \in \om\scr{n}}} w((x,i),(x,i+1))= \exp\Big( h_x \int_0^1 \n(\om\scr{n})_x(t) \, \dd t\Big)(1+o(1))
			\] 
			as $n \to \infty$.
			
			We now flip our perspective. Fix a configuration $\m \sim \P_\L^{\rm ARC}$. We take $\eps > 0$ small (in particular, small enough so that $\eps < |t - t'|$ where $t$ and $t'$ are the time coordinates of any two distinct arrows in $\m$). We say that another current configuration $\n$ is within $\eps$ of $\m$ if there is a bijection between the two sets of arrows which preserves the endpoints (i.e. $x,y \in \Lambda$), type (i.e. $\zeta,\zeta' \in \left\{ \pm  \right\}$) and modifies each time-coordinate by at most $\eps / 2$. Note that with these definitions if $\m$ is alternating and $\n$ is within $\eps$ of $\n$ it is automatically also alternating.

			We let $C\scr{n}(\m,\eps)$ be the set of dimer configurations $\om\scr{n} \in \Om_{\Lambda\scr{n}}$ such that $\n(\om\scr{n})$ is within $\eps$ of $\m$. It is an easy counting exercise that
			\begin{equation}\label{eq:counting}
				|C\scr{n}(\m,\eps)| = \prod_{x \sim y} 2^{|\n^{c_{xy}}_{xy}|} \times \prod_{x \sim y} (\eps n)^{|\n^+_{xy}|+|\n^-_{xy}|} \times 2^{\i(n)} \times (1+o(1))
			\end{equation} 
			as $\n \to \infty$ for $\eps$ sufficiently small. The second factor in \eqref{eq:counting} can be considered as choosing the $i$ for the horizontal edge $(x,i)(y,j)$ which will eventually correspond to a given arrow $(x,\zeta)(y,\zeta')$ at time $t$ in $\m_{xy}$. There are $2n \times \eps \times ( 1 + o(1))$ choices of $i$ which result in a time-coordinate in $(t-\eps / 2,t+\eps / 2)$ however only half($+o(1)$) of these have the right parity to match $\zeta$. The first factor in \eqref{eq:counting} is the number of choices for $j$ once $(x,i)$ has been chosen which is either two ($j = i \pm 1$) or one ($j=i$) depending on whether
			\[
				c_{xy} = -\zeta \zeta' \text{ or } \zeta \zeta'.
			\]
			The last factor is there as for any isolated vertex $x$ there are exactly two dimer configurations for the subgraph $\left\{ x \right\} \times \Z_{2n}$.

			Putting this all together, we see that if $\m$ is alternating
			\[
			\sum_{\om\scr{n} \in C\scr{n}(\m,\eps)} w(\m) = 2^{\iota(\n)} \times \prod_{x \sim y} (\eps J_{xy}) ^{|\n_{xy}^{+}|} (\eps K_{xy})^{|\n_{xy}^{-}|} \times \exp\Big(\sum_{x \in \Lambda} h_x \int_0^1 \n_x(t) \,\dd t\Big)  \times (1+o(1)).
			\]
			It only remains to justify using \eqref{eq:limitass} which we can do by bounding the contribution to $Z^{\varnothing}_{\L\scr{n}}$ of configurations with more than $L$ horizontal edges by at most $c^L / L!$ for some $c = c(\Lambda,J,K) > 0$. Indeed, each dimer configuration is encoded just by its horizontal edges so summing over \emph{all} the possible subsets of edges easily leads to the bound. The remaining part of this theorem is a simple extension of the considerations here and we leave it to the reader.
		\end{proof}
		\bfig
		\includegraphics[width=14.5cm]{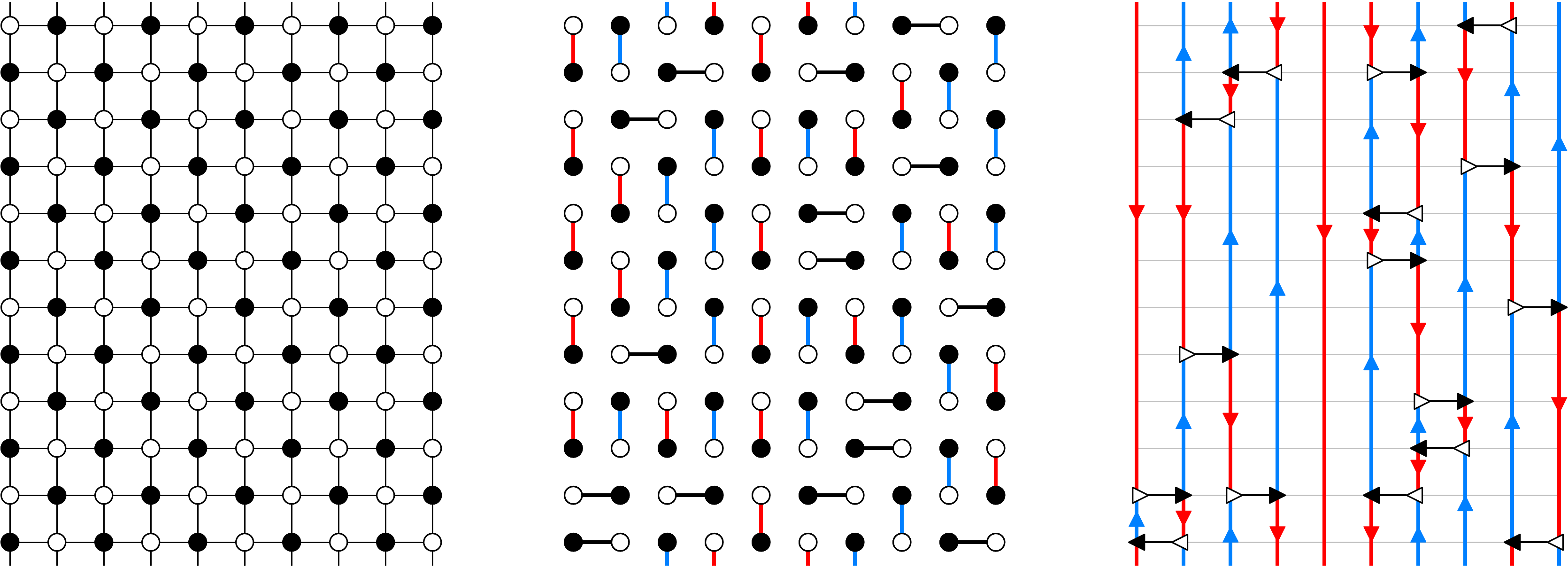}
		\caption{Dimers as currents in the case $K_{xy}\equiv0$ and $\Lambda$ is bipartite (including the hypercubic lattice). Left: the graph ${\Lambda^{(n)}} = \Lambda \times \{ 0, 1, \dots, n-1 \}$; Middle: a dimer configuration on $\bs\Lambda_n$, with horizontal dimers coloured black, and vertical dimers coloured red or blue, depending on whether their upper vertex is black or white; Right: the same dimer configuration re-illustrated as an alternating current, with space-time arrows occurring only at discrete times.
		}
		\label{fig dimers arrows}
		\efig
		
		\bfig
		\includegraphics[width=14.5cm]{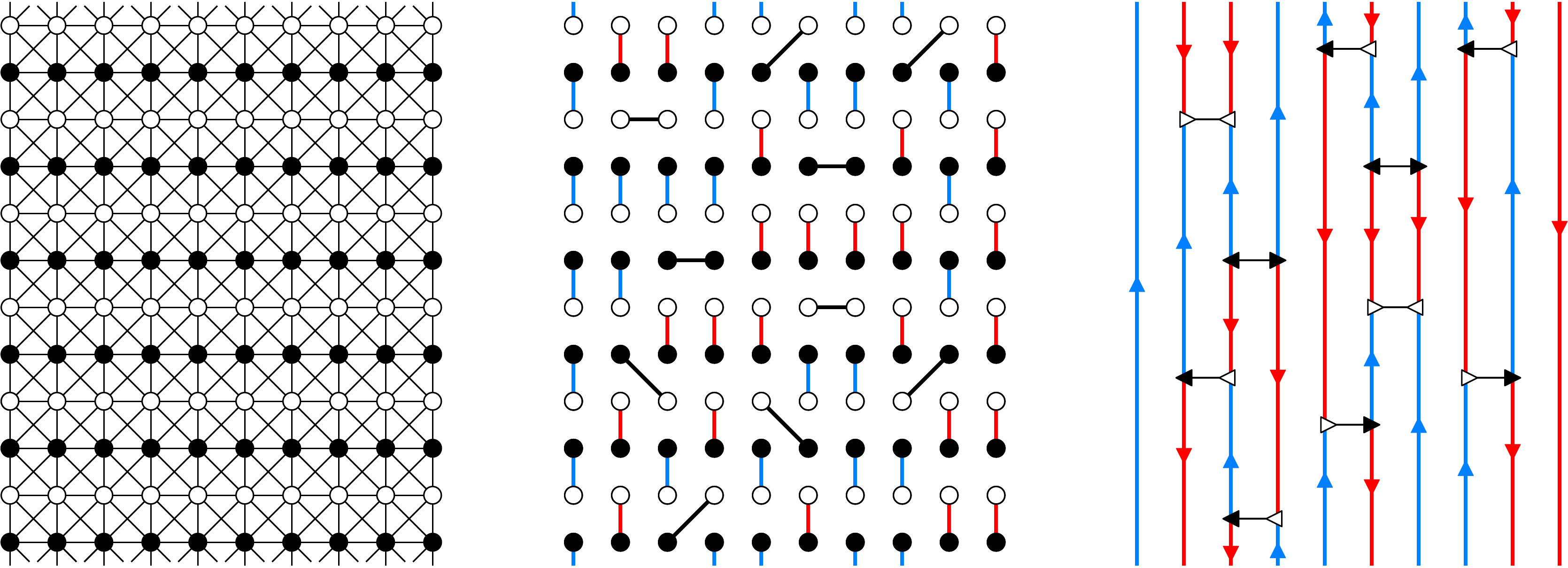}
		\caption{Dimers as currents in the case of a general graph $\Lambda$. Left: the graph ${\Lambda^{(n)}} = \Lambda \times \{ 0, 1, \dots, n-1 \}$; Middle: a dimer configuration on $\bs\Lambda_n$, with horizontal dimers coloured black, and vertical dimers coloured red or blue, depending on whether their upper vertex is black or white; Right: the same dimer configuration re-illustrated as an alternating current, with space-time arrows occurring only at discrete times.
		}
		\label{fig dimers arrows two}
		\efig

		\begin{remark}\label{remark:bead}
			Suppose that we restrict to the one-dimensional case $\L  = \left\{ -L,\ldots,L-1 \right\}$ with periodic boundary conditions, and $K \equiv 0$.
			By conditioning the alternating random current model so that every arrow is orientated from left to right we obtain the (finite-volume) bead model, a system of interlaced particles introduced in \cite{boutillier2009bead}. The infinite-volume version can be obtained by appropriately rescaling time and sending $J \to \infty$. One way to see this is to consider the dimer limit (as in Figure~\ref{fig dimers arrows}) with every horizontal edge deleted. This leads to considering a limit of the dimer model on the \emph{hexagonal lattice}, which is exactly the construction of the bead model in \cite{boutillier2009bead}.\footnote{Note that other this special case, the limiting procedure on the square lattice in Theorem \ref{thm dimer rep XY} requires a genuine dependence of the dimer weights on $n$, unlike in \cite{boutillier2009bead} where the dependence is only in the `magnetic field', a type of gauge transform.} So, one could consider a one-dimensional (non-Hermitian) Hamiltonian 
			\[
				\frac{1}{2} \sum_{x \in \L} J(1+\alpha) \sigma\scr{+}_x\sigma\scr{-}_{x+1} + J(1-\alpha) \sigma\scr{-}_x\sigma\scr{+}_{x+1}, 
			\] 
			whose probabilistic representation interpolates between the bead model for $\alpha = 1$ and the alternating random current model for $\alpha = 0$.
		\end{remark}

		\subsection{Proofs of the geometric correlation inequalities}
		\label{sec proofs ineq XY}

		\begin{proof}[Proof of Theorem \ref{thm XY SL}]
Let $o \in S \subset \Lambda' \subset \Lambda$ and $x \not\in S$. We use Theorem \ref{thm dimer rep XY} to write each spin-spin correlation 
\[
	\langle \sigma\scr\eps_o \sigma\scr{\eps'}_x \rangle_{\Lambda}^{\rm XY} \quad \text{ for }\eps,\eps' \in \left\{ \pm \right\} 
\] 
as a dimer correlation, to which we then apply Theorem \ref{thm:dimers-simon-lieb} with the separating set $S\scr{n} = S \times \Z_{2n}$ and ${\Lambda'}\scr{n} = \Lambda \times \Z_{2n}$. In the limit $n \to \infty$, we recover (noting that the sum over the boundary of $S\scr{n}$ results in an integral over $[0,1)$)
\begin{equation}\label{eq:signsl}
	\langle \sigma\scr\eps_o \sigma\scr{\eps'}_x \rangle_{\Lambda}^{\rm XY} \leq \sum_{\zeta, \zeta' \in \left\{ \pm \right\}} \sum_{\substack{y \in S, y \not\in S \\ y \sim y'}} \max(J_{yy'},K_{yy'}) \int_0^1 \langle \sigma\scr\eps_o \sigma\scr\zeta_y(s) \rangle_{\Lambda'}^{\rm XY} \langle \sigma\scr{\zeta'}_{y'}(s) \sigma\scr{\eps'}_x \rangle_{\Lambda}^{\rm XY} \, \dd s + (y \leftrightarrow y'),
\end{equation} 
where the last term is the previous one with the roles of $y$ and $y'$ interchanged.
We now bound $J^{\zeta\zeta'}_{yy'} \leq \max(J_{yy'},K_{yy'})$ so that we can perform the sum over $\zeta$ and $\zeta'$, using $\sigma\scr+ + \sigma\scr- = \sigma\scr{1}$. We then sum \eqref{eq:signsl} over the four possible choices of $\eps$ and $\eps'$, eventually resulting in 
\[
	\langle \sigma\scr1_o \sigma\scr{1}_x \rangle_{\Lambda}^{\rm XY} \leq \sum_{\substack{y \in S, y \not\in S \\ y \sim y'}} \max(J_{yy'},K_{yy'}) \int_0^1 \langle \sigma\scr1_o \sigma\scr1_y(s) \rangle_{\Lambda'}^{\rm XY} \langle \sigma\scr{1}_{y'}(s) \sigma\scr{1}_x \rangle_{\Lambda}^{\rm XY} \, \dd s+ (y \leftrightarrow y')
\] 
\end{proof}

\begin{proof}[Proof of Theorem \ref{thm XY MMS}]
	We again invoke the dimer representation, with the choice of colouring $c(x,i) = c(y,i)$ for all $x,y \in \L$. As mentioned in Remark \ref{remark:bipartite}, $\Lambda\scr{n}$ is bipartite since $K \equiv 0$. There are two type of reflections we can make:
	\begin{itemize}
		\item (Vertical reflections) If $R$ is a reflection through vertices of $\Lambda$, it naturally extends to $\Lambda\scr{n}$. Therefore just one application of Theorem \ref{thm:dimers-MMS} suffices to obtain the result, using the fact (since $K \equiv 0$) that
			\[
			\langle \sigma_x\scr1 \sigma_y\scr1(t) \rangle_\Lambda^{\rm XY} =  2\langle \sigma_x\scr+ \sigma_y\scr-(t) \rangle_\Lambda^{\rm XY}.
		\]
		\item (Horizontal reflections) If $0 \leq s \leq t \leq 1 / 2$, then we can consider the map $R\scr{n} : \L\scr{n} \to \L\scr{n}$ given by
			\[
				R\scr{n}(x,i) = (x, (L - i) \mod 2n)
			\] 
			where $L$ is the nearest even integer to $n \times (t+s)$, which is clearly a reflection through vertices which preserves the weights if $h \equiv 0$. Theorem \ref{thm:dimers-MMS} again gives the result, with a similar argument for when $1 / 2 \leq s \leq t \leq 1$.
	\end{itemize}
\end{proof}

\section{Applications of the Simon--Lieb inequality}
\label{sec KMS}
\def\a{\alpha}
\def\b{\beta}
\def\l{\lambda}
The main tool used in this section is the following `mixing estimate', in the sense that it compares correlation functions between two states. It is stated in very general terms, though the proofs of Theorem \ref{thm:exp-regime}, Lemma \ref{lem:pressure} and Theorem \ref{thm KMS} will all only need various special cases.
\\[0.8em]
\noindent We fix two finite domains $\Lambda'\subset\Lambda \subset \Z^d$ (or possibly $\L = \L' = \T_L$) and operators $A$ and $B$ which are finite sums of the form
\[
A = \sum_{\alpha} A_{\alpha} \sigma\scr{\zeta_{\alpha_1}}_{x_{\alpha_1}} \cdots \sigma\scr{\zeta_{\alpha_{|\alpha|}}}_{x_{\a_{|\alpha|}}}
\quad \text{ and }\quad
B = \sum_{\beta} B_{\beta} \sigma\scr{\zeta_{\beta_1}}_{x_{\beta_1}} \cdots \sigma\scr{\zeta_{\beta_{|\beta|}}}_{x_{\beta_{|\beta|}}},
\]
where all $x_{\alpha_i}\in\Lambda'$ and $x_{\beta_i}\in\Lambda$, with signs $\zeta_{\a_i}, \zeta_{\beta_i} \in \left\{ \pm \right\}$. We additionally require that (1) $A$ and $B$ are Hermitian and (2) each coefficient $A_{\alpha}, B_{\beta}$ is nonnegative. We consider $B$ as a perturbation to the Hamiltonian $H^{\mathrm{XY}}_\Lambda$ and define:
\be
\langle \mathbf\cdot \rangle_{\Lambda,\beta}^{\mathrm{XY},\lambda B} = \frac1{\Tr \e{-\beta H_\Lambda^\mathrm{XY} + \lambda B}} \Tr \big( \mathbf\cdot \e{-\beta H_\Lambda^\mathrm{XY} + \lambda B} \big).
\ee

\begin{proposition}\label{prop:mixing} Fix $\Lambda' \subset \L$, and let $A,B$ be as above. Then for any $\lambda \geq 0$,
	\begin{equation}\label{eq:mix}
		\langle A \rangle_{\L,\beta}^{{\rm XY},\l B} - \langle A \rangle_{\L',\beta}^{\rm XY,0} \leq 2d C(\beta) \sum_{\substack{\alpha \\ 1 \leq i \leq k_\alpha}} A_\alpha \sum_{y \in \partial \Lambda'} \langle \sigma\scr{1}_{x_{\alpha_i}}\sigma\scr{1}_{y} \rangle_{\Lambda',\beta}^{\rm XY} + C(\beta) \lambda \sum_{\alpha,\beta} \sum_{\substack{1 \leq i \leq |\a| \\ 1 \leq j \leq |\beta|}} A_{\alpha}  B_{\beta} \langle \sigma\scr{1}_{x_{\alpha_i}} \sigma\scr{1}_{x_{\beta_j}} \rangle_{\L',\beta}^{\rm XY},
	\end{equation} 
	where $C(\beta)$ is from Lemma \ref{lemma:finenergy}. 
\end{proposition}
Some comments on \eqref{eq:mix} are in order, which should be considered as a `generalised' version of the Simon--Lieb inequality. The two terms on the right hand side will be referred to as the `boundary' and `bulk' terms respectively. In the bulk term, note that only pairs $(\beta,j)$ such that $x_{\b_j} \in \Lambda'$ play any role. We will use this result for the following special cases:
\begin{itemize}
	\item (Uniqueness in Theorem \ref{thm:exp-regime}) We apply the result with 
		\be
	A = \sigma\scr{\zeta_1}_{x_1}\ldots\sigma\scr{\zeta_k}_{x_k},
		\ee
		and $B = 0$. Then, there is no bulk term and we have
		\begin{equation}\label{eq:uniqueest}
		\langle A \rangle_{\Lambda,\beta}^{\rm XY} \leq \langle A \rangle_{\Lambda',\beta}^{\rm XY} + C' \times \sum_{i = 1}^k \sum_{y \in \partial\Lambda'} \langle \sigma\scr{1}_{x_i}\sigma\scr{1}_{y} \rangle_{\Lambda',\beta}^{\rm XY}.
		\end{equation} 
	\item (Magnetisation in Lemma \ref{lem:pressure}) We apply the result with $\Lambda = \Lambda'$, $A = \sigma\scr{1}_0 = \sigma\scr+_0 + \sigma\scr-_0$ and $B = \sum_{x\in\Lambda}\sigma_x\scr{1}$. Then $\langle A \rangle_{\L,\beta}^{\rm XY} = 0$ and only the bulk term appears, so we have
		\begin{equation}\label{eq:magest}
			\langle \sigma\scr{1}_0 \rangle_{\L,\beta}^{{\rm XY}, \lambda B} \leq \lambda C(\beta) \sum_{x \in \Lambda} \langle \sigma\scr{1}_0\sigma\scr{1}_x \rangle_{\Lambda,\beta}^{\rm XY}.
		\end{equation} 
	\item (The pressure in Theorem \ref{thm KMS}). Here, we fix $\Lambda = \Lambda' = \T_L$. For various choices of $A=B$, using various symmetries of the torus, this leads to the `torus mixing estimate' 
		\begin{equation}\label{eq:torusmix}
		\langle A \rangle_{\T_L,\beta}^{{\rm XY}, \lambda A} - \langle A \rangle_{\T_L,\beta}^{\rm XY} \leq \l c_A C(\beta) \sum_{x \in \T_L} \langle \sigma\scr{1}_{0} \sigma\scr{1}_{x} \rangle_{\T_L,\beta}^{\rm XY},
		\end{equation} 
		where $c_A$ is a constant depending only on $A$. 
\end{itemize}
The proof of Proposition \ref{prop:mixing} later in this section relies on Lemma \ref{lemma:dimerlebowitz}, and follows similar ideas to \cite[Theorem 6.1]{BFS}. Though the proof is more analytic, we explain also how to view it more geometrically (Remark \ref{remark:geometric}).

\begin{proof}[Proof of Theorem \ref{thm:exp-regime} ]
	We work with boxes $\Lambda_L$ but the arguments apply equally well to tori $\T_L$. We fix $\beta \in \textnormal{Exp}_{\Z^d}$ so there exists a state $ \langle \cdot \rangle_{}^{} \in \mathcal{L}_\beta$ and $N \geq 1$ sufficiently large so that
	\begin{equation}
		C(\beta) \sum_{x \in \partial \Lambda_N \cup \partial \Lambda_{N+1}}  \langle \sigma_0\scr1\sigma\scr1_x \rangle_{}^{} < 1 / 2,
	\end{equation}
	where $C(\beta) = C(d,\beta J, \beta K)$ is as in Remark \ref{remark:notime}.
	Since the infinite volume state is a limit of finite volume states by assumption, there must exist a finite domain $\Lambda' \supset \Lambda_{N+1}$ such that
	\begin{equation}\label{eq:finitecriterion}
		\vp_\beta(\L_N;\L') = C(\beta) \sum_{x \in \partial \Lambda_N \cup \partial \Lambda_{N+1}}  \langle \sigma\scr1_0\sigma\scr1_x \rangle_{\Lambda',\beta}^{\rm XY}  < 1 / 2.
	\end{equation}
	Note \eqref{eq:finitecriterion} is only defined in terms of a finite-volume state and so remains true for any $\beta_1$ sufficiently close to $\beta$ (also using that the $C(\beta)$ from Lemma \ref{lemma:finenergy} is continuous in $\beta$).
	By \eqref{eq:simonuseful}, we obtain (using the standard iteration argument):
	\begin{equation}\label{eq:expdecay}
		\langle \sigma_0\scr1\sigma\scr1_x \rangle_{\Lambda, \beta_1}^{\rm XY} \leq \vp_{\beta}(\L_N;\L')^{n / (2N)} \leq ( 1 / 2)^{n / (2N)},
	\end{equation}
	assuming that $\Lambda \supset \Lambda_n$ and $|x| \geq n$, for all $n \geq N$. Here it is important that after $n / (2N)$ iterations of Simon--Lieb using the box $\Lambda_N$, we are still within the domain $\Lambda$.\footnote{We could also require that the translated copies of the box $\Lambda'$ also do not leave the domain $\Lambda$ but this is actually not needed, if a little peculiar at first sight. All that is needed is that $\Lambda$ and $\Lambda'$ are identical on $\Lambda_{N+1}$, as this is where the switching occurs, which is also why the  proof still works if $\Lambda'$ is a torus.}
	\\[0.8em]
	\noindent As mentioned, to prove the uniqueness of the limit it suffices to consider any polynomial 
	\[
		\eta = \sigma\scr{\zeta_1}_{x_1}\ldots\sigma\scr{\zeta_k}_{x_k}
	\] 
	where $x_1,\ldots,x_k$ all belong to the fixed box $\Lambda_L$ and $\zeta_1,\ldots,\zeta_k \in \left\{ \pm 1 \right\}$, and to show that for all $n \geq 1$ and all $\Lambda \supset \Lambda' \supset \Lambda_{n+1}$, we have
	\begin{equation}\label{eq:quasimon}
	\langle \eta \rangle_{\Lambda,\beta}^{\rm XY} \leq \langle \eta \rangle_{\Lambda',\beta}^{\rm XY} + \varepsilon(n),
\end{equation}
	where $\varepsilon(n) \to 0$ as $n \to \infty$. 
	Using the estimate \eqref{eq:uniqueest}, a consequence of Proposition \ref{prop:mixing}, we have
	\begin{align}
		\langle \eta \rangle_{\Lambda,\beta}^{\rm XY} \leq \langle \eta \rangle_{\Lambda',\beta}^{\rm XY} + C' \sum_{i = 1}^k \sum_{y \in \partial \Lambda'} \langle \sigma\scr{1}_{x_i}\sigma\scr{1}_{y} \rangle_{\Lambda',\beta}^{\rm XY}   \\ 
		\leq \langle \eta \rangle_{\Lambda',\beta}^{\rm XY} + C' k n^{d-1} (1 / 2)^{n / (2N)},
	\end{align}
	where we used \eqref{eq:expdecay} in the last inequality.
	The `quasi-monotonicity' in \eqref{eq:quasimon}, and so the uniqueness of the limit, follows immediately from the previous display.
\end{proof}

\begin{remark}
	A small adaptation of the proof gives that if $\beta \in \textnormal{Exp}_{\Z^d}$ then also the space-time observables
	\[
		\langle \sigma\scr{\zeta_1}_{x_1}(t_1)\ldots\sigma\scr{\zeta_k}_{x_k}(t_k) \rangle_{\Lambda_L,\beta}^{\rm XY}
	\] 
	converge as $L \to \infty$ for all $t_1,\ldots, t_k \in [0,1)$ so long as $t_1 \leq \ldots \leq t_n$.
\end{remark}

\noindent We now define the pressure functional rigorously. Write $\caI$ for the set of translation-invariant interactions with $\sum_{X\ni0}\tfrac{1}{|X|}||\Phi_X||<\infty$. 
An {\it interaction} is a family of local Hermitian operators, $\Phi = (\Phi_X)_{X \subset \bbZ^d}$, where the operator $\Phi_X$ has support $X$. We denote $\Phi^{\rm XY}$ the interaction for the quantum XY model, namely
\be
\Phi^{\rm XY}_X = \begin{cases} J_{xy} (\sigma_x\scr+ \sigma_y\scr- + \sigma_x\scr- \sigma_y\scr+) + K_{xy} (\sigma_x\scr+ \sigma_y\scr+ + \sigma_x\scr- \sigma_y\scr-) & \text{if } X = \{x,y\} \in E, \\ h_x \sigma_x\scr3 & \text{if } X = \{x\}, \\ 0 & \text{otherwise.} \end{cases}
\ee
Given $\Phi = (\Phi_X)_X \in \caI$, we define 
\[
	P_L(\Phi) = \lim_{L \to \infty} \frac1{L^d} \log \Tr \exp(\sum_{x \in \bbT_L} \sum_{X \ni 0} \frac{1}{|X|}\tau_x \Phi_X),
\] 
where we consider $\tau_x \Phi_X$ under the usual quotient map $\Z^d \to \bbT_L$. It is known that $P_L(\Phi)$ converges to a convex function $P(\Phi)$ as $L \to \infty$.
As mentioned, we use the shorthand notation
\begin{equation}\label{eq:pressuredef}
	P_{L,A}(\l) = P(\Phi^{\rm XY} + \l \Psi^A)
\end{equation}
where $\Psi^A$ is an interaction with $\sum_{X \ni 0} \frac{1}{|X|} \Psi^A_X = A$, and similarly write $P_A(\l) = \lim_{L \to \infty} P_{L,A}(\l)$. We will often use the fact that 
\be
\langle A \rangle_{\bbT_L}^{{\rm XY}, \lambda B} = \frac{\rm{d}}{\rm{d}\lambda}P_{L,A}(\l),
\ee
where $B = \sum_{x \in \bbT_L} \tau_x A$.

\begin{lemma}\label{lem:pressure}
	If $\beta \in \textnormal{Exp}_{\Z^d}$ then:
	\begin{enumerate}
		\item The spontaneous magnetisation vanishes: 
			\begin{equation}\label{eq:sponmag}
				\lim_{\lambda \to 0} \lim_{L \to \infty} \langle \sigma\scr1_0 \rangle_{\L_L}^{{\rm XY}, \lambda \sum_{x \in \L_L} \sigma\scr{1}_x} = 0
			\end{equation} 
		\item The pressure $\beta \mapsto P(\beta\Phi^{\rm XY})$ is differentiable on $\textnormal{Exp}_{\Z^d}$.
	\end{enumerate}
\end{lemma}
\begin{remark}
	Using the correlation inequalities from \cite{gallavotti1971proof}, it follows that the spontaneous magnetisation also vanishes in the $\sigma\scr2$ direction if additionally $J \geq K$.
\end{remark}
\begin{remark}
	We note that it was proven by Koma and Tasaki \cite{koma-tasaki} that if there is long range order (e.g. for $d\ge3$ and sufficiently large $\beta$ as proven by Dyson, Lieb and Simon \cite{DLS}), then the spontaneous magnetisation is instead strictly positive. 
\end{remark}

\noindent We will often use the quantity
\[
	\chi_L(\beta) := C(\beta) \sum_{x \in \T_L} \langle \sigma\scr{1}_0\sigma\scr{1}_x \rangle_{\T_L,\beta}^{\rm XY}.
\] 
It follows from the proof of Theorem \ref{thm:exp-regime} (and in particular \eqref{eq:expplusdef} which also holds for tori) that if $\mathcal{K}$ is any compact subset of $\textnormal{Exp}_{\Z^d}$ then
\begin{equation}\label{eq:chibound}
	\sup_{\beta \in \mathcal{K}} \sup_{L \geq 1} \chi_L(\beta) < \infty.
\end{equation} 
\begin{proof}[Proof of Lemma \ref{lem:pressure}]  
	We start with \eqref{eq:sponmag}. By \eqref{eq:magest}, we have with $B = \sum_{x\in\Lambda}\sigma_x\scr{1}$,
	\be
	\langle \sigma_o\scr{1} \rangle_{\L,\beta}^{{\rm XY},\lambda B} \leq 4 C(\beta) \lambda \sum_{x \in \Lambda} \langle \sigma_o\scr{1}\sigma\scr{1}_x \rangle_{\Lambda,\beta}^{\rm XY}.
	\ee
	Theorem \ref{thm:exp-regime} permits us to use the estimate \eqref{eq:expplusdef} to control the sum on the right hand side and so we see there is a constant $c < \infty$ independent of $L$ such that
	\be
	\langle \sigma_o\scr{1} \rangle_{\L,\beta}^{{\rm XY},\lambda B} \leq \lambda c \quad \text{ for all $\l \geq 0$ and $L \geq 1$,}
	\ee
	from which the result easily follows. 
	\\[0.8em]
	\noindent We now turn to the second part of Lemma \ref{lem:pressure}. Write $A=\tfrac{1}{2}\sum_{z \sim 0} (J+K)\sigma\scr{1}_0\sigma\scr{1}_z + (J-K)\sigma\scr{2}_0\sigma\scr{2}_z$ and define $B = \sum_{x \in \bbT_L} \tau_x A$. We note that $B=-H_{\bbT_L}^{\rm XY}$. By our assumption $J,K \geq 0$, $A$ and $B$ fulfil the criteria for Proposition \ref{prop:mixing}. Note $\langle \cdot \rangle_{\T_L,\beta+\lambda}^{\rm XY} = \langle\cdot\rangle^{{\rm XY},\lambda B}_{\bbT_L,\beta}$. The finite-volume pressure $P_L(\beta\Phi^{\rm XY})$ has derivative
	\be
		\frac\dd{\dd\beta} P_L(\beta\Phi^{\rm XY}) =  \langle A \rangle_{\T_L,\beta}^{\rm XY}.
	\ee
	  \eqref{eq:torusmix} we therefore have for $\l \geq 0$
	\begin{multline}
		\frac\dd{\dd\beta} P_L((\beta+\l)\Phi^{\rm XY}) - \frac\dd{\dd\beta} P_L(\beta\Phi^{\rm XY}) = \langle A \rangle_{\T_L,\beta+\lambda}^{\rm XY} - \langle A \rangle_{\T_L,\beta}^{\rm XY} \\\leq \l \times c_A C(\beta) \sum_{x \in \T_L} \langle \sigma\scr{1}_{0} \sigma\scr{1}_{x} \rangle^{\rm XY}_{\T_L, \beta} = \l \times c_A  \times \chi_L(\beta). 
	\end{multline} 
	The last bound is uniform in $L$ and again relies on \eqref{eq:expplusdef} (which also applies to tori). Moreover, the left-hand side is non-negative, for which we do not need any correlation inequality but just that
	\be
		\frac{\dd^2}{\dd\beta^2} P_L(\beta\Phi^{\rm XY}) = \frac{1}{|\T_L|}\int_{0}^1 \Bigl\langle \Big(\sum_{x \in \T_L} \tau_x A \Big) \Big(\sum_{x \in \T_L} \tau_x A \Big)(t) \Bigr\rangle_{\T_L}^{\rm XY}\, \dd t
	\ee
	is non-negative. Thus, we see that on compact subsets of $\textnormal{Exp}_{\Z^d}$ the derivative of the function $\beta \mapsto P_L(\beta\Phi^{\rm XY})$ is uniformly Lipschitz with a constant independent of $L$. This is sufficient to conclude that the infinite-volume pressure $P(\beta\Phi^{\rm XY})$ is differentiable.
\end{proof}

\begin{proof}[Proof of Theorem \ref{thm KMS}] 
	Recall that due to the characterisation of KMS states in terms of tangent functionals to the pressure \eqref{eq:tangent}, in order to prove \eqref{eq:S1KMS}--\eqref{eq:S3KMS} it suffices to prove that the pressure $P_{A}(\l)$ is differentiable at $\l=0$ for appropriate operators $A \in \mathfrak{A}$ (see e.g. \cite{israel} or \cite[Proof of Theorem 6.2.42]{brat2}). 
	\\[0.8em]
	We start with \eqref{eq:S1KMS}, which is actually very similar to the magnetisation estimate \eqref{eq:sponmag}. Let $k \geq 1$ and set 
	\be\label{eq:A-KMS1}
		A = \sigma\scr{1}_{x_1}\ldots\sigma\scr{1}_{x_k}, 
	\ee
	and $B = \sum_{x \in \bbT_L}\tau_x A$. The operators $A$ and $B$ indeed satisfy the conditions of Proposition \ref{prop:mixing}. By \eqref{eq:torusmix} we have that
	\begin{equation}\label{eq:S1torusmix}
		\langle A \rangle_{\T_L,\beta}^{{\rm XY},\l B} - \langle A \rangle_{\T_L,\beta}^{\rm XY} \leq \l \times  c_A C(\beta) \sum_{x \in \T_L} \langle \sigma\scr{1}_{0} \sigma\scr{1}_{x} \rangle_{\T_L,\beta}^{{\rm XY}} = \lambda \times c_A  \times \chi_L(\beta),
	\end{equation} 
	whenever $\l \geq 0$. Recall that we have $\frac{\rm{d}}{\rm{d}\lambda}P_{L,\Psi}(\l) = \langle A \rangle_{\T_L,\beta}^{{\rm XY},\lambda B} \geq 0$ for $\l \geq 0$. Therefore by \eqref{eq:S1torusmix} we have
\be
	\frac{\rm{d}}{\rm{d}\lambda}P_{L,A}(\l) - \frac{\rm{d}}{\rm{d}\lambda}P_{L,A}(0) \leq \lambda \times c_A  \times \chi_L(\beta) \quad \text{ for all $\l \geq 0$.} 
\ee
Since $k$ is odd, it is easy to see that the function $P_{L,A}(\l)$ is even in $\lambda$ and so its derivative is odd. Therefore we can upgrade the previous display to 
\be
	\Big| \frac{\rm{d}}{\rm{d}\lambda}P_{L,A}(\l) \Big| \leq \lambda \times c_A  \times \chi_L(\beta) \quad \text{ for all $\l > 0$.}
\ee
This bound, with $\sup_{L \geq 1} \chi_L(\beta) < \infty$, is strong enough to ensure that the infinite-volume pressure $P_{A}(\l)$ is differentiable at $\lambda=0$ and moreover that the derivative is zero. 
\\[0.8em]
\noindent The argument for \eqref{eq:S2KMS} is extremely similar. 
If $k$ is odd then we have that
\[
				\tau(\sigma^1_{x_1}\ldots \sigma^1_{x_k}) = 0 = \tau(\sigma^2_{x_1}\ldots \sigma^2_{x_k})
\] 
simply by the above and the symmetry between $\sigma\scr{1}$ and $\sigma\scr{2}$ when $K \equiv 0$. Going forward, we may thus assume $k$ is even. We use instead
\[
\Phi = \sigma\scr{1}_{x_1}\ldots\sigma\scr{1}_{x_k} - \sigma\scr{2}_{x_1}\ldots\sigma\scr{2}_{x_k}.
\] 
We can expand $A$ in terms of $\sigma\scr{+}$ and $\sigma\scr{-}$ operators as
\begin{align*}
	\Phi &=  
	(\sigma\scr{+}_{x_1} + \sigma\scr{-}_{x_1})\ldots
	(\sigma\scr{+}_{x_k} + \sigma\scr{-}_{x_k}) + (-1)^{k / 2}
	(\sigma\scr{+}_{x_k} - \sigma\scr{-}_{x_k})\ldots
(\sigma\scr{+}_{x_1} - \sigma\scr{-}_{x_1})  \\ &=  \sum_{\zeta : \{1,\ldots,k\} \to \{ \pm \}} (1 + (-1)^{k / 2} \prod_i{\zeta_i}) \sigma\scr{\zeta_1}_{x_k}\ldots\sigma\scr{\zeta_k}_{x_k}.
\end{align*}
which has all non-negative coefficients. Therefore $A$ and $B$ satisfy the conditions of Proposition \ref{prop:mixing} and \eqref{eq:torusmix} applies. Finally we note that (since $K \equiv 0$) the pressure $P_{L,A}(\l)$ is again even in $\lambda$ so the argument is concluded exactly as before to obtain
\[
\tau (\sigma\scr{1}_{x_1}\ldots\sigma\scr{1}_{x_k} - \sigma\scr{2}_{x_1}\ldots\sigma\scr{1}_{x_k}) = 0
\] 
for any translation-invariant KMS state $\tau$. 
\\[0.8em]
\noindent Finally, we turn to \eqref{eq:S3KMS}. At first glance, we seem stuck since the operator $A = \sigma\scr{3}_{x_1}\ldots\sigma\scr{3}_{x_k}$ does not necessarily have non-negative coefficients when expanded into $\sigma\scr{+}$ and $\sigma\scr{-}$. For each $\zeta, \zeta' \in \left\{ \pm \right\}$, the operator
\be
	A' := 1 + \zeta A = 2\sigma\scr{\zeta}_{x_1}\sigma\scr{-\zeta}_{x_1}\ldots\sigma\scr{\zeta}_{x_k}\sigma\scr{-\zeta}_{x_k}
\ee 
does however, and moreover the two interactions $\Psi^A,\Psi^{A'}$ induce the same finite-volume state. Therefore, using Proposition \ref{prop:mixing} and \eqref{eq:expplusdef} we have that
\be
	\zeta \Big( \langle A \rangle_{\T_L,\beta}^{{\rm XY},\l B} -  \langle A\rangle_{\T_L,\beta}^{\rm XY} \Big) \leq c(A) \times \chi_L(\beta) \times \l, 
\ee
for all $\l \geq 0$, where $B=\sum_{x\in\bbT_L}\tau_x A'$. Leveraging the choice of $\zeta$ and $\zeta'$ we then have
\be
	\Big| \frac{\rm{d}}{\rm{d}\lambda}P_{L,B}(\l) - \frac{\rm{d}}{\rm{d}\lambda}P_{L,B}(0) \Big| \leq c(A) \times \chi_L(\beta) \times |\l|,
\ee
for \emph{all} $\l \in \R$. Again, together with \eqref{eq:chibound}, this implies the infinite-volume pressure $P_B$ is differentiable at $\l = 0$ with derivative zero.
\end{proof}

\begin{remark}\label{remark:geometric}
	We mention that Proposition \ref{prop:mixing} can also be justified geometrically, using that the pertubed state $\left< \cdot \right>_{}^{}$ also has a limiting `dimer' representation, with new types of `gadgets' appearing in the expansion. For example, if $B = \sigma\scr{1}_{x_1} \ldots\sigma\scr{1}_{x_4}$, or suitable sums thereof, then we are led to a random covering of $\L\scr{n}$ using not just dimers but also certain plaquettes (or \emph{tetramers}). One can then run the same argument as in Theorem \ref{thm:dimers-simon-lieb}, except for breaking the path at its first run in with a plaquette (after which it is no longer defined) and otherwise at its exit from $\L'$. These two possibilities lead exactly to the two terms in \eqref{eq:mix}.
\end{remark}

\begin{proof}[Proof of Proposition \ref{prop:mixing}]
	
	First of all we may assume that $\L = \L'$. Indeed, we can view $\langle \cdot \rangle_{\L,\beta}^{\rm XY}$ as a perturbation of the state which has zero coupling constants on edges not contained within $\L'$ (see \cite[Section 6]{BFS} for the same trick). 
	\\[0.8em]
	\noindent So, to prove \eqref{eq:mix} we start by expanding out $\langle A \rangle_{\L}^{{\rm XY},\lambda B}$  in terms of $\langle \cdot \rangle_{\L,\beta}^{\rm XY}$ (using the Duhamel expansion) as 
	\begin{equation}\label{eq:expansion}
		\langle A \rangle_{\L}^{{\rm XY},\lambda B}
		=
		\frac{\Tr \exp(-\beta H_\Lambda^{\rm XY})}{\Tr \exp(-\beta H_\Lambda^{\rm XY} + \lambda B)} \times \sum_{k \geq 0} \frac{1}{k!} \int_{t_1,\ldots,t_k \in [0,1)} \lambda^k \Bigl\langle A \mathcal{T} \left[ B(t_1) \ldots B(t_k) \right] \Bigr\rangle_{\L,\beta}^{\rm XY}.
	\end{equation} 
	We turn our attention to the correlator (for $k \geq 1$)
	\[
		\Bigl\langle A \mathcal{T} \left[ B(t_1) \ldots B(t_k) \right] \Bigr\rangle_{\L,\beta}^{\rm XY},
	\]
	which can be expanded as a linear sum of (limits of) appropriate monomer correlation functions using Theorem \ref{thm dimer rep XY}, or more precisely \eqref{eq:multipoint}. As such we can apply Lemma \ref{lemma:dimerlebowitz} with the set $X$ representing any correlator arising from the operator $A$ and the set $Y$ representing those coming from any of $B(t_1) \ldots B(t_k)$. This results in 
	\begin{multline}\label{eq:inleb}
		\langle A \mathcal{T} \left[ B(t_1) \ldots B(t_k)  \right] \rangle_{\L,\beta}^{\rm XY} \leq 
		\langle A \rangle_{\L,\beta}^{\rm XY} \langle \mathcal{T} \left[ B(t_1) \ldots B(t_k)  \right] \rangle_{\L,\beta}^{\rm XY} \\
		+ \sum_{\alpha,\beta}\sum_{\substack{1 \leq r \leq k \\ 1 \leq i \leq k_\alpha \\ 1 \leq j \leq l_\beta}} \bigl\langle \sigma\scr{\zeta_{\alpha_i}}_{x_{\alpha_i}}\sigma\scr{\zeta_{\beta_j}}_{x_{\beta_j}}(t_r) \bigr\rangle_{\L,\beta}^{\rm XY} \Bigl\langle A^{[\alpha,i]}  \mathcal{T} \left[ B(t_1) \ldots B (t_{r-1}) B^{[\beta,j]}(t_r) B(t_{r+1}) \ldots B(t_k)  \right] \Bigr\rangle_{\L,\beta}^{\rm XY}.
	\end{multline}
	In the second term above, we use the notation
	\[
		A^{[\alpha,i]} = A_{\a} \sigma\scr{\zeta_{\a_1}}_{x_{\a_1}} \ldots \sigma\scr{\zeta_{\a_{i-1}}}_{x_{\a_{i-1}}}
		\sigma\scr{\zeta_{\a_{i+1}}}_{x_{\a_{i+1}}}
		\ldots\sigma\scr{\zeta_{\a_{k_\a}}}_{x_{\a_{k_\a}}}
	\]
	and similar for $B^{[\beta,j]}$.
	We consider the two terms on the right hand side of \eqref{eq:inleb} separately. Firstly, by inserting the first term in the bound \eqref{eq:inleb} into the right hand side of \eqref{eq:expansion} (together with the terms for $k \in \{0,1\}$), we get 
	\be
		\langle A \rangle_{\L,\beta}^{\rm XY} \times \frac{\Tr \exp(-\beta H_\Lambda^{\rm XY})}{\Tr \exp(-\beta H_\Lambda^{\rm XY} + \lambda B)} \times \sum_{k \geq 0} \frac{1}{k!} \int_{t_1,\ldots,t_k \in [0,1)} \lambda^k \Bigl\langle \mathcal{T} \left[ B(t_1)\ldots B(t_k)  \right] \Bigr\rangle_{\L,\beta}^{\rm XY} 
	\ee
	which results in $\langle A \rangle_{\L,\beta}^{\rm XY}\times \langle \i \rangle_{\L,\beta}^{{\rm XY},\l B} = \langle A \rangle_{\L,\beta}^{\rm XY}$ in \eqref{eq:mix} after the series has been resummed. 
	\\[0.8em]
	For the second term in \eqref{eq:inleb}, we first replace each $\sigma\scr{\pm}$ with $\sigma\scr{1}$ and then apply Lemma \ref{lemma:finenergy} 
	\be
		\langle \sigma\scr{\zeta_{\alpha_i}}_{x_{\alpha_i}}\sigma\scr{\zeta_{\beta_j}}_{x_{\beta_j}}(t_r) \rangle_{\L,\beta}^{\rm XY} \leq 
		C(\beta) \langle \sigma\scr{1}_{x_{\alpha_i}}\sigma\scr{1}_{x_{\beta_j}} \rangle_{\L,\beta}^{\rm XY}.
	\ee
	For each $(\alpha,\beta,i,j)$, we then obtain $C(\beta) \langle \sigma\scr{1}_{x_{\alpha_i}}\sigma\scr{1}_{x_{\alpha_j}} \rangle_{\L,\beta}^{\rm XY}$ multiplied by
	\be
		\frac{\Tr \exp(-\beta H_\Lambda^{\rm XY})}{\Tr \exp(-\beta H_\Lambda^{\rm XY} + \lambda B)}
		\times \sum_{k \geq 1} \sum_{1 \leq r \leq k} \frac{\l^k}{k!} \int_{t_1,\ldots,t_k \in [0,1)}  \Bigl\langle A^{[\alpha,i]} \mathcal{T} \left[ B(t_1) \ldots B(t_{r-1}) B^{[\beta,j]}(t_r) B(t_{r+1}) \ldots B(t_k)  \right]  \Bigr\rangle_{\L,\beta}^{\rm XY}.
	\ee
	By symmetry the sum over $1 \leq r \leq k$ is redundant, so we can pull out a factor of $\l$ and relabel $k \to k+1$ to get 
	\begin{multline}
		\frac{\Tr \exp(-\beta H_\Lambda^{\rm XY})}{\Tr \exp(-\beta H_\Lambda^{\rm XY} + \lambda B)} \times \l \sum_{k \geq 0}  \frac{\l^k}{k!} \int_{t_1,\ldots,t_k,t \in [0,1)}  \Bigl\langle  A^{[\alpha,i]}\mathcal{T} \left[ B(t_1) \ldots B(t_{r-1}) B^{[\beta,j]}(t) B(t_{r+1}) \ldots B(t_k)  \right] \Bigr\rangle_{\L,\beta}^{\rm XY} \\
		= 
		\l \int_{t \in [0,1)} 
		\langle A^{[\alpha,i]} B^{[\beta,j]}(t) \rangle_{\L}^{{\rm XY},\l B}
	\end{multline} 
	after using the Duhamel expansion once again. It only remains to bound
	\be
		\langle A^{[\alpha,i]} B^{[\beta,j]}(t) \rangle_{\L}^{{\rm XY},\l B} \leq A_\alpha  B_\beta
	\ee
	which is true because we can first replace each $\sigma^{\pm}$ by $\sigma^{1}$ (which is still true under $\langle \cdot \rangle_{\L}^{{\rm XY},\l B}$ as $B$ has non-negative entries) and we have, noting $B$ is Hermitian, that $\langle \sigma\scr{1}_{x_1}\ldots\sigma\scr{1}_{x_n} \rangle_{\L}^{{\rm XY},\l B} \leq 1.$
\end{proof}

\begin{proof}[Proof of Theorem \ref{thm:xxz}]
	The majority of the argument was explained in Section \ref{subsec:XXZ}. We describe here only the interacting dimer model which occurs as a `drop-in replacement' in Theorem \ref{thm dimer rep XY} and is used to prove \eqref{eq:XXZ-SL}. 
	\\[0.8em]
	\noindent The weight of a dimer configuration $\om\scr{n}$ on $\L\scr{n}$ is now given not just by the weights \eqref{eq:weightdef} but multiplied by the interaction $w\scr{\Delta}(\om\scr{n})$ given by
	\[
	\prod_{x \sim y} \prod_{\substack{(x,i)(x,i+1) \in \om\scr{n}}} \exp\Big( \frac{\Delta}{n} c_{(x,i)}c_{(y,i)} \Big( \i((y,i)(y,i+1) \in \om\scr{n}) - \i((y,i)(y,i+1) \not\in  \om\scr{n})\Big)\Big).
	\]
	The key property of the interaction is that it is local, so that if $\om\scr{n}_1$ and $\om\scr{n}_2$ only differ in a region $S \times \Z_{2n}$ for a subset $S \subset \L$, then
	\begin{equation}\label{eq:weightbound}
		|\log({w\scr{\Delta}(\om\scr{n}_1)}) - \log({w\scr{\Delta}(\om\scr{n}_2)})| \leq \sum_{\substack{x \sim y \\ x \in S}} \sum_{i \in \Z_{2n}} \frac{|\Delta|}{n} \leq 4 \times (2d) |S| \Delta.
	\end{equation} 
	We now apply the switching argument in the proof of Theorem \ref{thm:dimers-simon-lieb}, starting with a configuration $\om_{\rm r}$ sampled from the interacting measure in $\L\scr{n}$ and $\om_{\rm b}$ from the non-interacting measure in $S\scr{n}$. The main difference is that \eqref{eq:weightpreserving} is no longer an equality and we instead have
	\[
		w(\om_{\rm r}'') w(\om_{\rm b}'') \leq \exp\big(|\Delta| \times 4 \times (2d) |S|\big) w(\om_{\rm r}) w(\om_{\rm b}').
	\] 
	This is because $\om_{\rm r}''$ and $\om_{\rm r}$ only differ on $S\scr{n}$ so \eqref{eq:weightbound} applies. After all, we have the following inequality
	\[
	\langle \sigma\scri_0\sigma\scri_x(t) \rangle_{\Lambda,\beta}^{\rm XXZ, \Delta} \leq \exp( 4|\Delta| \times (2d) |S|)  \sum_{\substack{y \in S, y' \not\in S \\ y \sim y'}}\int_0^1 \max(J,K) \big< \sigma\scri_0\sigma\scri_y(s) \big>_{S,\beta}^{\rm XY} \big< \sigma\scri_{y'}\sigma\scri_{x}(t-s) \big>_{\Lambda,\beta}^{\rm XXZ, \Delta}.
	\]
	Using Lemma \ref{lemma:finenergy} for the XY correlation function and taking the supremum over $t \in [0,1)$ we get
	\begin{equation}\label{eq:XXZ-SL2}
	K_\L(0,x)
	\leq \exp( 4|\Delta| \times (2d) |S|)  C(\beta) \sum_{\substack{y \in S, y' \not\in S \\ y \sim y'}} \big< \sigma\scri_0\sigma\scri_y \big>_{S,\beta}^{\rm XY} K_\L(y',x).
	\end{equation}
	where we define $K_\L(0,x) = \sup_{t \in [0,1)} \langle \sigma\scri_0\sigma\scri_x \rangle_{\L}^{\rm XXZ,\Delta}$. Since $\beta \in \textnormal{Exp}_{\Z^d}$ and $\eqref{eq:expplusdef}$ holds we can first find $S$ sufficiently large, and then choose $\eps = \eps(S)$ sufficiently close to one such that for all $|\Delta| \leq \eps$
	\[
	\exp( 4|\Delta| \times (2d) |S|)  C(\beta) \sum_{\substack{y \in S, y' \not\in S \\ y \sim y'}} \big< \sigma\scri_0\sigma\scri_y \big>_{S,\beta}^{\rm XY} < 1 / 2,
	\]
	which together with \eqref{eq:XXZ-SL2} implies the desired exponential decay for $K_{\L}(0,x)$ and so for $\langle \sigma\scri_0\sigma\scri_x \rangle_{\L}^{XXZ,\Delta}$.
\end{proof}

\begin{remark}\label{remark:diagonal}
	The argument above extends readily to any perturbation of $H^{\rm XY}$ composed of all the translates of $\Delta \sigma\scr3_0 \sigma\scr3_{x_1} \ldots \sigma\scr3_{x_k}$ for a suitably small $\Delta$. These perturbations are essentially the only ones which result in a `random current' representation with both the same configuration space as the ARC and all non-negative weights.
\end{remark}

\appendix

\section{}

\subsection{Finite energy estimate.}
We now prove a simple estimate controlling the behaviour of correlation functions in the time direction. Note that when $K \equiv 0$ the statement is true with $C = 1$ by Theorem \ref{thm XY MMS}.
\begin{lemma}\label{lemma:finenergy}
	Fix $d \geq 1$ and let $J,K \geq 0$. There exists $C = C(d,J,K) \geq 0$ such that for all $\Lambda \subset \Z^d$ (including tori) with $x,y \in \Lambda$ we have
	\[
		\langle  \sigma\scr1_x\sigma\scr1_y(t) \rangle_{\Lambda, J, K}^{\rm XY} \leq C \times \langle  \sigma\scr1_x\sigma\scr1_y \rangle_{\Lambda, J, K}^{\rm XY}		\quad \text{ for all $t \in [0,1)$.}
	\]
	The constant $C(d,J,K)$ is explicit and continuous in $J$ and $K$.
\end{lemma}
\begin{proof}
	We drop $J$ and $K$ from the notation and also assume that $x \neq y$.\footnote{Otherwise the inequality reduces to $\langle \sigma\scr1_x\sigma\scr1_x(t) \rangle_{\Lambda}^{\rm XY} \leq 1$ which is trivial.} We will obtain upper and lower bounds on $\langle \sigma\scr{1}_x\sigma\scr{1}_y(t) \rangle_{\L}^{\rm XY}$ which are independent of $t$. First, using the Simon--Lieb inequality with the set $S = \Lambda \setminus {y}$ we have
	\begin{equation}\label{eq:sllast}
	\langle \sigma_x\scr1 \sigma_y\scr1(t) \rangle_{\Lambda}^{\rm XY} 
	\leq \sum_{\substack{z \in \Lambda \\ z \sim y}} \int_0^1 \max(J,K) \langle \sigma_x\scr1 \sigma_z\scr1(s) \rangle_{\Lambda \setminus \left\{ y \right\} }^{\rm XY}  \, \dd s.
\end{equation} 
On the other hand, we can prove using the alternating random current representation that
\begin{equation}\label{eq:finenergycurr}
	\langle \sigma_x\scr\zeta \sigma_y\scr{\zeta'}(t) \rangle_{\Lambda}^{\rm XY} \geq \frac{Z_{\Lambda \setminus \left\{ y \right\}}^{\rm XY}}{Z_{\Lambda}^{\rm XY}} \times 
	\max_{\zeta'' \in \left\{ \pm 1 \right\}} \max_{\substack{z \in \Lambda \\ z \sim y}} \max_{s \in [0,1)} J^{\zeta'\zeta''} \langle \sigma_x\scr\zeta \sigma_z\scr{\zeta''}(s) \rangle_{\Lambda \setminus \left\{ y \right\} }^{\rm XY}  \, \dd s,
\end{equation} 
where we write $J^+ = J$ and $J^- = K$ for brevity.
To prove \eqref{eq:finenergycurr} one first expresses the left hand side in terms of the alternating random current representation. A lower bound is then achieved by restricting to the event $\mathcal{A}_{z,s,\zeta''}$ that $y$ has exactly one incoming (or outgoing depending on $\zeta'$) arrow, and further choosing the other endpoint of this arrow (i.e. $z$), its time coordinate (i.e. $s$) and the type of the arrow (i.e. $\zeta''$). The probability of the event $\n \in \mathcal{A}_{z,s,\zeta''}$ produces the appropriate correlation in the graph $\Lambda \setminus \left\{ y \right\}$ between $x$ and $z$ appearing in the right hand side of \eqref{eq:finenergycurr}.
\\[0.8em]
\noindent To control the ratio of partitions functions we can use
\begin{equation}\label{eq:finenergypart}
	{Z_\Lambda^{\rm XY}} \leq {Z_{\Lambda \setminus \left\{ x,y \right\}}^{\rm XY}} \times \exp( 2d \max(J,K)). 
\end{equation} 
Indeed, again using the ARC representation for $Z^{\rm XY}_{\Lambda}$ and crudely expanding over all the arrows in $\n$ incident to $y$, ignoring the alternating condition at $y$ and replacing each $\sigma\scr{\pm}_z$ with $\sigma\scr{1}_z$, we have
\begin{equation}\label{eq:onevertexexpansion}
	Z^{\rm XY}_{\Lambda} \leq Z^{\rm XY}_{\Lambda \setminus \left\{ y \right\}} \times \sum_{\substack{n \geq 0}} \frac{\max(J,K)^n}{n!} \sum_{z_1,\ldots,z_{n} \sim y} \int_{[0,1)^{n}} \langle \mathcal{T}\big( \prod_{i=1}^{n} \sigma\scr{1}_{z_i}(t_i) \big)  \rangle_{\Lambda \setminus \left\{ y \right\}}^{\rm XY} \, \dd s. 
\end{equation} 
It is clear that \eqref{eq:finenergypart} follows from bounding each correlation in \eqref{eq:onevertexexpansion} by $1$.
\\[0.8em]
\noindent To conclude, we define 
\[
A(z,s) = \max(J,K) \times \langle \sigma_x\scr1 \sigma_z\scr1(s) \rangle_{\Lambda \setminus \left\{ y \right\} }^{\rm XY}
\]
for $z \sim y$ and $s \in [0,1)$. By averaging \eqref{eq:finenergycurr} over $\zeta, \zeta' \in \left\{ \pm 1 \right\}$, together with \eqref{eq:finenergypart}, we get that
\begin{equation}\label{eq:lowerlast}
	\langle \sigma_x\scr1 \sigma_y\scr1(t) \rangle_{\Lambda}^{\rm XY} 
	\geq \exp(-2d \max(J,K)) \max_{\substack{z \sim y \\ s\in [0,1)}} A(z,s) 
\end{equation}
and by recalling \eqref{eq:sllast} we also have
\begin{equation}\label{eq:upperlast}
	\langle \sigma_x\scr1 \sigma_y\scr1(t) \rangle_{\Lambda}^{\rm XY} \leq \sum_{\substack{z \in \Lambda \\ z \sim y}} \int_0^1 A(z,s) \, \dd s \leq (2d) \max_{\substack{z \sim y \\ s \in [0,1)}} A(z,s).
\end{equation}
The upper and lower bounds in \eqref{eq:upperlast} and \eqref{eq:lowerlast} are independent of $t$ and therefore the result follows immediately by choosing $C = (2d)  \times \exp(2d \max(J,K))$.
\end{proof}

		\noindent\textbf{Acknowledgements}
		DU thanks TU Vienna for organising a useful and pleasant visit. We thank Fabio Toninelli for pointing out the reference \cite{Stephan2021}. ML and KR were supported by the Austrian Science fund (FWF) SFB ``Discrete Random Structures'' 10.55776/F1002, and LH and ML were supported by the FWF Standalone grant ``Spins, Loops and Fields'' P 36298. 

		\noindent\textbf{AI statement.}
		Artificial intelligence tools were used at no stage of this project (not even for the figures!). 
		
		\renewcommand{\refname}{\small References}
		\printbibliography

	\end{document}